\documentclass[11pt,letterpaper]{article}
\usepackage[T1]{fontenc}
\usepackage{iftex}
\ifPDFTeX\usepackage[utf8]{inputenc}\fi
\usepackage{lmodern,amsmath,amssymb,graphicx,booktabs,placeins,microtype,xcolor}
\usepackage[margin=0.93in,footskip=25pt]{geometry}
\usepackage{xurl}
\usepackage[colorlinks=true,urlcolor=blue!52!black,linkcolor=black]{hyperref}
\hypersetup{pdfauthor={Alexander V. Spirov},pdftitle={Surface geometry and mechanochemical feedback in models of gastrulation}}
\title{\bfseries Surface geometry and mechanochemical feedback in models of gastrulation}
\author{Alexander V. Spirov\\[4pt]
\small I. M. Sechenov Institute of Evolutionary Physiology and Biochemistry,\\
\small Russian Academy of Sciences, St. Petersburg, Russia\\[3pt]
\small \href{mailto:spirov@iephb.ru}{spirov@iephb.ru}\qquad
\href{https://orcid.org/0000-0002-0509-6203}{ORCID 0000-0002-0509-6203}}
\date{}
\begin{document}
\maketitle
\vspace{-2em}
\begin{abstract}

How can a folding epithelium alter a pattern that in turn drives further folding? In a reaction--diffusion model, equal-area spheroids selected different dipole orientations. On an amphioxus-inspired surface, changing the distribution of growth switched the lobe in which the pattern developed, even at matched final area and neck radius. We then modeled myosin II recruitment during posterior endoderm invagination in \emph{Drosophila}. Replaying identical epithelial motion while increasing the gap to the vitelline membrane by 0.50\,\(\mu\mathrm{m}\) reduced the peak excess myosin signal ahead of the fold by 95\%. In a model calibrated to the reference wave, increasing Fog supply or decreasing receptor uptake accelerated the fold. Experiments show a broader myosin profile and slower invagination under these perturbations. We therefore introduced an attachment fraction that increases both mechanical resistance and myosin recruitment. In a longitudinal section, a parameter set selected using these experimental trends increased the fitted decay length from 3.21 to 5.40\,\(\mu\mathrm{m}\) and reduced the speed of the leading contour from 2.20 to approximately 1.76\,\(\mu\mathrm{m}\)/min under either perturbation. Instantaneous attachment equilibrium also recovered both trends, leaving attachment kinetics unresolved. On a transversely corrugated sheet, the sign of the speed response depended on the contour and observation window. Measuring both the spatial extent of activation and the advance of the fold can therefore distinguish models that reproduce the same reference wave.


\end{abstract}
\section{Introduction}\label{introduction}

Gastrulation changes the geometry of an epithelium while its cells continue to receive, transport, and produce signals. Invagination can bring different regions into close spatial proximity while preserving a longer route along the epithelial sheet. Growth changes that route and changes the area over which a surface-bound species is distributed. The resulting concentration differences can involve both transient redistribution and the amplification of a spatial mode.

Early pattern--form models formalized the feedback between biochemical patterns and embryonic shape. A sea urchin gastrulation model produced different symmetry changes during gut invagination and extension as the coupled system developed (Spirov, 1993). Subsequent work analyzed secondary symmetry breaking and proposed mechanisms by which the geometry generated by one pattern could influence the next (Spirov, 1998). These studies motivate a quantitative test of the geometry-to-pattern part of the feedback loop. In the first set of experiments we prescribe surface motion and hold the chemistry fixed, which allows us to ask how much pattern selection follows from the surface geometry and local dilation.

Diffusion-driven instability relates the kinetics of a uniform state to the spatial eigenvalues of its domain (Turing, 1952; Krause et al., 2021). Simulations on spheres and growing manifolds show that symmetry, growth, and anisotropy influence the patterns that can appear (Varea et al., 1999; Krause et al., 2019). On evolving domains local dilation changes the reference state, and the time-dependent equations can be required to predict onset (Van Gorder et al., 2021). In addition, a linear instability alone does not determine the late nonlinear outcome (Krause et al., 2024). We therefore combine fixed-surface spectra with nonlinear time integration.

We use equal-area spheroids to test shape-dependent orientation, then introduce an asymmetric neck to generate a mode that distinguishes two connected lobes. We then compare uniform and spatially biased increases in area as the neck forms. The two growth protocols have matched final area and midplane radius. We measure both differences in lobe means and variation within each lobe, which distinguishes an early between-lobe contrast from a late localized dipole.

A second geometric variable comes into play when a tissue approaches another surface. Two epithelia with identical intrinsic metrics can lie at different distances from a substrate. During \emph{Drosophila} gastrulation, contraction near the posterior pole initiates an inward fold of the endoderm. A wave of contractile activity then travels toward the anterior along the dorsal epithelium (Bailles et al., 2019). Figure 1 shows why the motion of the wave and the motion of a cell are distinct. As successive cells enter the fold, the site of folding advances along the embryo.

Consider a cell just ahead of the fold. Its outer, apical surface approaches the vitelline membrane surrounding the embryo. Integrins help anchor the cell to this membrane. As myosin II accumulates at the apical surface, contraction increases. The cell detaches and bends inward as the next cells engage the membrane (Collinet et al., 2024). The secreted ligand Folded gastrulation (Fog) activates signaling through the receptor Smog. Receptor uptake and integrin-dependent adhesion help shape the spatial profile of contractile activity (Mundhe et al., 2026).

\begin{figure}[!htbp]
\centering
\includegraphics[width=0.98\linewidth,height=.60\textheight,keepaspectratio]{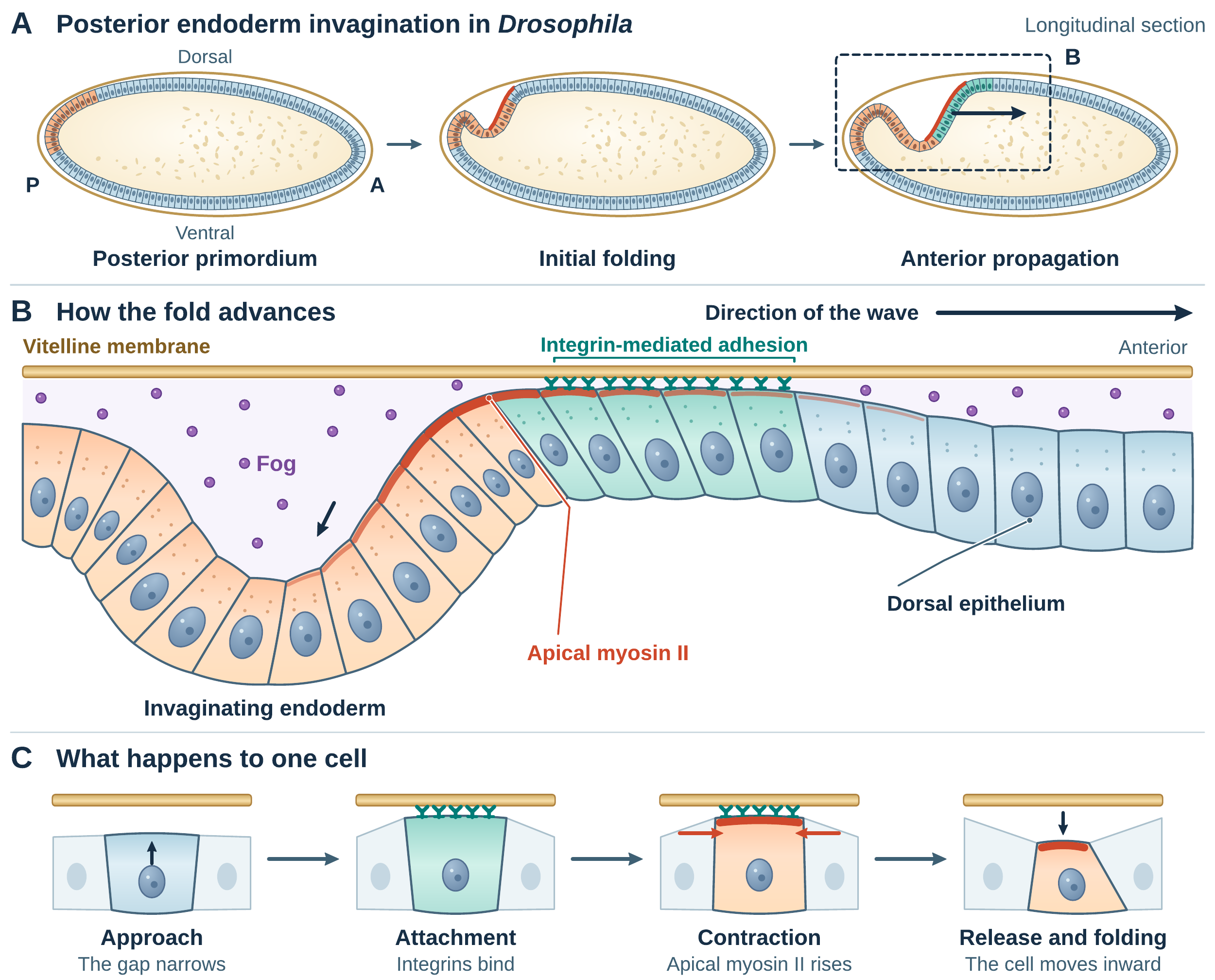}
\par\smallskip
\begin{minipage}{.98\linewidth}\small
\textbf{Figure 1. How a fold advances in the posterior endoderm of \emph{Drosophila}.} (A) Longitudinal sections with the posterior pole (P) on the left and the anterior pole (A) on the right. The posterior primordium folds inward. The arrow shows the direction of propagation. (B) Enlarged view of the boxed region. Purple dots represent extracellular Fog, teal links indicate integrin-mediated attachment and the red band marks apical myosin II. The oblique arrow indicates inward movement. (C) Successive states of one cell as the wave reaches it. The model starts with an existing fold and represents the advancing side of the invagination as a continuous sheet. Cell outlines, nuclei and ligand molecules illustrate the biology. They are not individually simulated. Original schematic based on Bailles et al.~(2019), Collinet et al.~(2024) and Mundhe et al.~(2026). Drawings are not to scale.
\end{minipage}
\end{figure}

The two models share a conservation law. Their kinetics and mechanical assumptions differ. We use the closed surfaces to isolate intrinsic transport and dilution, then hold these processes fixed in a replay of the fly model while varying substrate clearance. Finally, we release the constraint on shape, test the resulting wave against published measurements and separate two possible effects of adhesion on wave propagation.

\FloatBarrier
\section{Materials and methods}\label{materials-and-methods}

\subsection{Surface reaction--diffusion and linear stability}\label{surface-reactiondiffusion-and-linear-stability}

Let \(S(t)\) be a closed surface with metric \(g\). The concentrations \(X\) and \(Y\) are defined per unit of current surface area. In material coordinates, with \(\rho=\sqrt{\det g}\) and inverse metric \(g^{ij}\), the balance for either component \(U\) is

\[
\partial_t(\rho U)=\rho F_U+D_U\partial_i\left(\rho g^{ij}\partial_j U\right).
\]

The material derivative includes motion of the surface. Dividing by \(\rho\) gives the dilution term \(-U\partial_t\log\rho\). The metric thus enters both the diffusion operator and the local change in area. The calculations use spatially uniform reaction rates and constant isotropic diffusion coefficients,

\[
F_X=2+X^2Y-4.9X,\qquad F_Y=3.9X-X^2Y,\qquad
D_X=0.0016,\quad D_Y=0.008.
\]

These dimensionless parameters define a common Brusselator benchmark for the shape comparisons (Spirov \& Boinovich, 1985). At the equilibrium \((X_*,Y_*)=(2,1.95)\) on a fixed surface, each spatial eigenfunction with \(-\Delta_g\psi=q\psi\) gives a two-component linear equation with matrix

\[
J-qD=\begin{pmatrix}
2.9-0.0016q & 4\\
-3.9 & -4-0.008q
\end{pmatrix}.
\]

Its trace is negative for all \(q\geq0\) and its determinant is \(4-0.0168q+0.0000128q^2\). A mode grows if \(312.5<q<1000\). This criterion is applied only to fixed geometries. The nonautonomous trajectories include the local area term throughout.

\subsection{Spheroids and two-lobed surfaces}\label{spheroids-and-two-lobed-surfaces}

Closed spheroids have polar-to-equatorial semiaxis ratio \(s\) and area \(A_0=4\pi/525\). The polar and equatorial eigenvalues are computed separately in the \(m=0\) and \(|m|=1\) azimuthal sectors. The sphere radius is \(R_0=1/\sqrt{525}\). All fixed-area surfaces have spherical topology, so their area-averaged Gaussian curvature is \(4\pi/A_0\).

For the two-lobed surfaces, \(x\) is a material coordinate from \(-1\) to \(1\), \(\varphi\) is azimuth, and \(x=0\) divides the lobes. The reference narrow-neck shape has a larger right lobe (\(x>0\)). The starting sphere has equal halves. The reference radial profile is

\[
f_c(x)=c+(1-c)\left(1-e^{-(x/0.43)^2}\right)(1+0.40x).
\]

With the growth function \(V(x,t)\) and length scale \(a_g\), the axial position and distance to the axis are

\[
z(x)=a_g\int_0^x V(\xi,t)\,d\xi,\qquad
r(x)=a_g\sqrt{1-x^2}\,V(x,t) f_c(x).
\]

The shape parameter \(c\) decreases from 1 on the sphere to \(c_f=0.10\) at the end of the neck-forming trajectory. We set \(H=A/A_0\), \(\tau=\min(t/T,1)\), and \(s_t=3\tau^2-2\tau^3\). Then \(c=1-(1-c_f)s_t\) and \(H=1+(H_f-1)s_t\). Geometry is held fixed after \(t=T\). The main trajectories use \(T=60\).

In the uniform scaling protocol, \(V=1\) and \(a_g\) fixes the required total area. At a fixed value of \(c\), multiplying area by \(H\) divides all eigenvalues by \(H\). In the preferential growth protocol, \(a_g\) is set by the reference shape at \(A_0\). With \(p=\min(1,\max(0,-x/0.30))\), the stretch is

\[
V(x,t)=1+\beta p^2(3-2p)+(\sqrt{H}-1)e^{-(x/0.18)^2}.
\]

Bisection adjusts \(\beta\) at each time to attain the prescribed area. The central term gives \(V(0,t)=\sqrt H\), which matches the midplane radius of the uniform scaling protocol along the trajectory. The final radii in the main comparisons are 0.00723. The protocol changes lobe proportions and the neck profile while matching these two scalar measurements.

\subsection{Numerical methods and readouts}\label{numerical-methods-and-readouts}

For fixed shapes we use associated Legendre Galerkin bases in each azimuthal sector and Gauss--Legendre quadrature. Spatial spectra are computed from a symmetric generalized eigenproblem. The round-sphere spectrum \(q_\ell=525\ell(\ell+1)\) provides a check. Axisymmetric nonlinear controls are integrated using a variable-order backward differentiation formula. The oblate test uses a Fourier--Legendre discretization and a second-order implicit--explicit time step, with linear reaction and diffusion implicit. Supplementary Methods S1 gives the modal settings.

For evolving surfaces we use a conservative finite-volume discretization in \(x\) and a truncated cosine expansion in \(\varphi\). The cosine basis retains reflection symmetry about a seeded meridian. Reaction terms are evaluated on \(2M+3\) angular points for retained modes through order \(M\). The material amounts in each cell are advanced by a second-order implicit--explicit backward differentiation formula after a first-order starting step. Diffusion is evaluated on the new geometry, and the reaction source is extrapolated from the previous two steps. Regularity at the poles gives zero flux there, and the azimuth is periodic. The refinement comparison for uniform doubling changes \((N,M,\Delta t)\) from \((84,7,0.10)\) to \((144,9,0.05)\). The primary preferential growth run uses \((144,9,0.075)\). The initial fields are \(X=2+\delta\) and \(Y=1.95-0.35\delta\), with \(\delta=0.01(x+\sqrt{1-x^2}\cos\varphi)\).

The between-lobe contrast is the difference of area-weighted mean \(X\) in the right and left lobes. For each lobe we also compute angular RMS contrast by subtracting the azimuthal mean at each \(x\), squaring, and integrating over the lobe before dividing by its area and taking the square root. This measure is zero for any purely axial profile. Integrated angular variance is its square multiplied by lobe area. Equal diffusivities (\(D_X=D_Y=0.0016\)), constant total area during neck formation, and uniform growth of a sphere provide controls. Fixed-shape spectra from the finite-volume discretization are compared with the independent Galerkin results where available.

\subsection{A moving epithelial patch in the posterior endoderm}\label{a-moving-epithelial-patch-in-the-posterior-endoderm}

We model the advancing lip of the fold on the right in Fig. 1B. We first follow a longitudinal section, then extend it to a two-dimensional sheet embedded in three dimensions. Material coordinate \(x\) increases anteriorly, \(y\) runs across the sheet, and \(z=-h\) gives apical height. The vitelline membrane is a plane at \(z=\delta\). A fold variable \(u\) ranges from 0 in flat tissue to 1 in internalized tissue. A smoothed field \(u_s\) generates a short-range displacement \(P\) of more anterior tissue toward the membrane. Local internalization moves tissue away again. We prescribe this geometric rule,

\[
P(x,y)=\int_0^x e^{-(x-s)/L}u_s(s,y)\,\frac{ds}{L},\qquad
h=g_0(1-P)+H_du_s^2,\qquad C=\left[1-\frac{h+\delta}{g_0}\right]_+ .
\]

Here \([z]_+=\max(z,0)\) and \(C\) is a dimensionless proximity signal. Its finite range represents an effective interaction with the substrate. It does not measure molecular bond occupancy. The kernel specifies the anterior direction and a reach \(L\). Only the dynamics determine whether the fold travels and at what speed. The graph has metric \(g_{ij}=\delta_{ij}+\partial_i h\,\partial_j h\) and area factor \(J=\sqrt{1+|\nabla h|^2}\).

The steps in Fig. 1C provide a guide to the variables. The gap sets proximity \(C\), and the fold phase \(u\) records the extent of internalization. The variables \(b,i,m\) represent effective surface densities of receptor-associated Fog activity, active integrin and apical myosin II (MyoII), respectively. We rescale these activities independently. For \(w\) in this set we solve

\[
\partial_t(Jw)=\kappa\left[J S_w+D\,\partial_j(Jg^{j\ell}\partial_\ell w)\right].
\]

The sources in model time are

\[
S_b=F(1-b)-k(2-C)b,\qquad
S_i=\frac{aC(1+\gamma m)-i}{\tau_i},\qquad
S_m=k_m\{b(0.04+0.06C+i)-m\}.
\]

A maintained, spatially uniform Fog input \(F\) supports surface activity. Proximity reduces effective removal of this activity and promotes integrin engagement. MyoII reinforces integrin activation. We coarse-grain the receptor and downstream signaling steps into these rate laws. In particular, \(b\) is an activity per area and can change through local dilation. A bistable equation couples MyoII to tissue internalization,

\[
(1+\zeta i^2)\partial_t u=\kappa\{E\nabla^2u+r(1-u)[A(m)+4u(u-1/2)]\},
\]

\[
A(m)=\frac{[m-\theta]_+}{[m-\theta]_++0.065}.
\]

The Laplacian regularizes the fold in the reference material plane. Integrin engagement both raises contractile activity and increases resistance to motion. These are phenomenological assumptions. We start with a preformed posterior fold and no surface activity. The model omits genetic initiation and the transport of free extracellular Fog. No time-dependent rule moves the seed in the coupled runs.

\subsection{Separating transport, proximity and feedback}\label{separating-transport-proximity-and-feedback}

We first compute the coupled reference trajectory (M3). We then fix the initial geometry with \(C=0\) (M0), prescribe the full reference motion with \(C=0\) (M1), or prescribe the same motion and restore \(C\) at different clearances (M2). A rigid displacement of the membrane changes \(C\) while preserving the entire metric and area history. In M3, the same displacement can also change the motion. These comparisons separate the biochemical response to a prescribed shape from its effect on subsequent shape. Supplementary Methods S2 specifies the grids, parameters and controls.

We calibrated \(L\) and the common time conversion \(\kappa\) to approximate two published scales. Bailles et al.~(2019, Fig. 1d) measured a material activation speed of \(2.2\pm0.2\,\mu\mathrm{m}\)/min. Mundhe et al.~(2026, Fig. 3f) reported a reference MyoII decay length of \(3.18\pm0.29\,\mu\mathrm{m}\). We chose the other parameters in exploratory simulations. All published comparisons were known during model development. We used group summaries from the literature, with no embryo-level fitting or independent validation.

The fold front \(x_f\) is the most anterior crossing of \(u=0.10\). We estimate its speed from a linear fit over 13--26 min and also track a MyoII half-maximum contour. We fit a single exponential to the mean excess activity ahead of the front. As qualitative proxies for increased Fog expression and reduced receptor endocytosis we double \(F\) or halve \(k\), respectively, with other parameters fixed. The magnitudes of these changes are model choices. For the perturbations we compare the direction of fold motion changes with reported invagination speeds, keeping that comparison separate from the activation speed used for calibration.

\subsection{A second form of feedback through attachment and release}\label{a-second-form-of-feedback-through-attachment-and-release}

The response of M3 to altered Fog signaling motivated a second coupled model (M4). We retain all M3 parameters and introduce a local fraction \(p\) of additional load-bearing attachments. Basal integrin activity is already represented by \(i\) in M3. The fraction \(p\) describes the attachment and release illustrated in Fig. 1C. It refers to a material site, so its equation describes local binding and release without dilution. It starts at zero and obeys

\[
\tau_p\partial_t p=\kappa\{K i[b-b_c]_+(1-p)-R(u)p\},\qquad
R(u)=1+R_d\frac{u^4}{u^4+u_d^4}.
\]

Above the signaling threshold \(b_c\), integrin promotes extra attachment. Release accelerates as the tissue folds inward. The exponent four gives a steep but continuous transition. We use the same \(p\) to add a resistance \(\eta p^2\) to the factor multiplying \(\partial_t u\) and a recruitment term \(\chi p\) to the MyoII source,

\[
S_m=k_m\{b(0.04+0.06C+i+\chi p)-m\}.
\]

The equations describe an effective adhesive state. The threshold, binding and release rates, and coupling strengths are hypotheses. We selected them using the published length scales and direction of the speed response. No molecular binding rates were measured or inferred. The same parameter set is used for both perturbations. We compare separate removal of each coupling, constant release, and instantaneous equilibration of \(p\). We follow both the leading contour (\(u=0.10\)) and the middle of the fold (\(u=0.50\)) because a changing distance between them can give different velocities. Supplementary Methods S3 gives the parameters and numerical tests.

\section{Results}\label{results}

\subsection{Equal-area shapes select different dipoles}\label{equal-area-shapes-select-different-dipoles}

On the round sphere the three dipoles have \(q=1050\) and decay. Elongation to \(s=1.35\) places the polar dipole at \(q=876.05\), with a linear growth rate of 0.0931, while the equatorial pair remains above the upper band edge at \(q=1155.25\). Flattening to \(s=0.65\) places the equatorial pair at \(q=962.30\), while the polar mode lies at \(q=1262.64\). The upper band edge is crossed at \(s\approx1.0920\) on elongation and \(s\approx0.8117\) on flattening (Fig. 2). The polar-to-equatorial splitting is therefore sufficient to change orientation at fixed area.

In the nonlinear polar-seeded simulations the perturbation decays on the sphere and approaches a stationary polar contrast on the prolate spheroid. At \(t=140\) the latter has \(X\) from about 1.43 to 2.68. In the independently integrated oblate case the equatorial coefficient approaches 0.369 by \(t=400\), with \(X\) from 1.66 to 2.37 (Fig. S1). The high-concentration side is selected by the initial perturbation. The azimuth is undetermined by the axisymmetric oblate geometry.

\begin{figure}[!htbp]
\centering
\includegraphics[width=0.98\linewidth,height=.60\textheight,keepaspectratio]{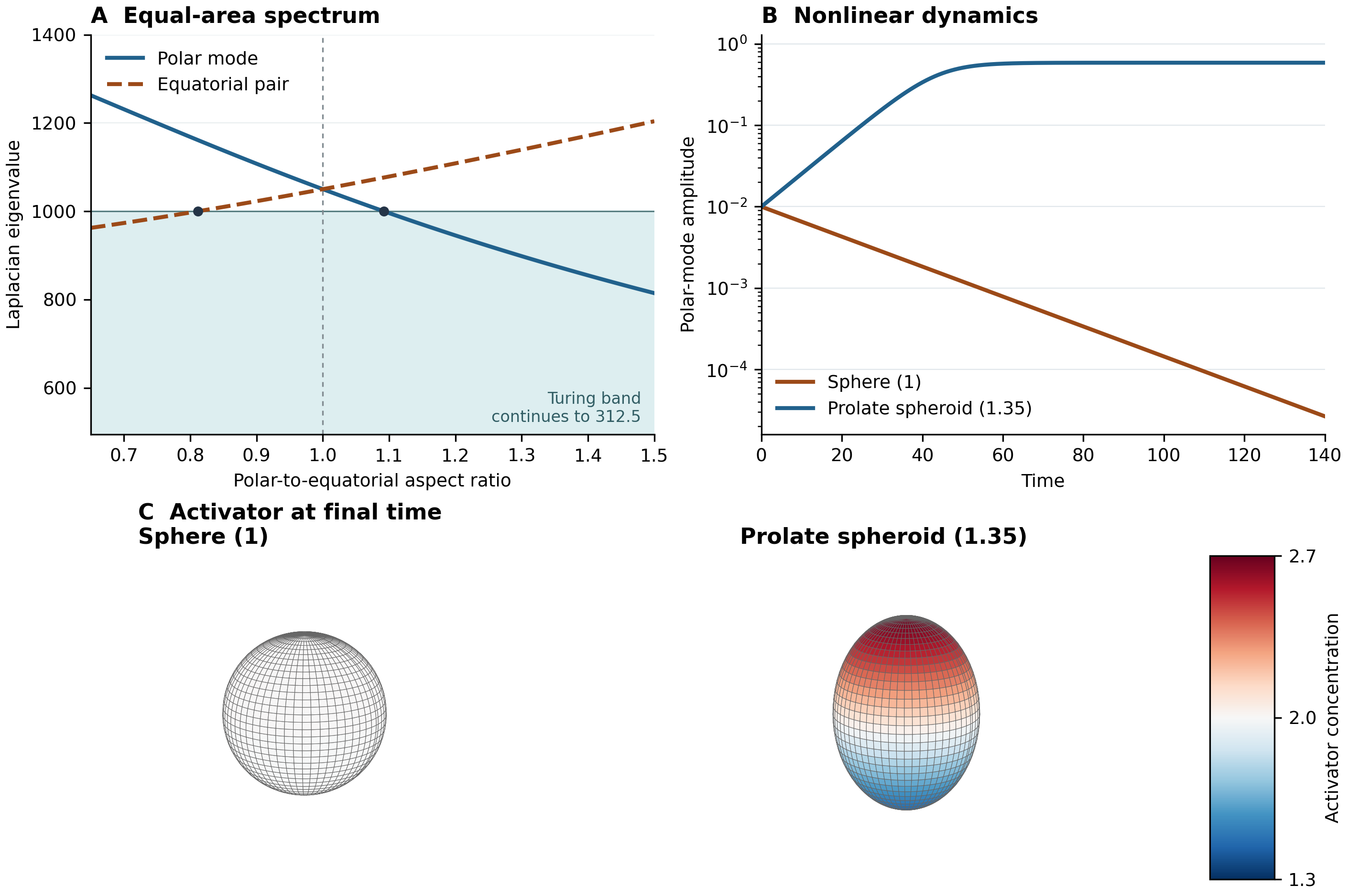}
\par\smallskip
\begin{minipage}{.98\linewidth}\small
\textbf{Figure 2. Equal-area spheroids select pattern orientation.} (A) Lowest polar and equatorial eigenvalues as the semiaxis ratio changes. The unstable band extends to \(q=312.5\), below the displayed range. Dots show threshold crossings. (B) Nonlinear time courses of the polar activator coefficient on the sphere and prolate spheroid. (C) Final activator profiles at \(t=140\) on common spatial and color scales. The oblate nonlinear case is shown in Fig. S1.
\end{minipage}
\end{figure}

\subsection{Neck narrowing creates a finite instability window at fixed area}\label{neck-narrowing-creates-a-finite-instability-window-at-fixed-area}

On the fixed-area family the first nonconstant axial eigenvalue decreases from 1050 on the sphere to 582.59 on an intermediate-neck shape (\(c=0.45\)) and to 218.56 on the narrow-neck shape (\(c=0.10\)). The mode therefore traverses both edges of the growth band. The corresponding midplane radii at the edges are approximately \(0.943R_0\) and \(0.216R_0\) (Fig. 3). The lower crossing is associated with weak interlobe coupling. The axial eigenfunction distinguishes large regions on either side of a narrowed neck and can vary at low diffusive cost.

Small axial perturbations in the nonlinear fixed-shape tests decay on the sphere and narrow-neck shape. On the intermediate shape they produce a persistent difference between lobes, with \(X\) from about 1.15 to 2.77 at \(t=160\). The azimuthal spectrum stayed above the band in the sampled family, with a minimum first angular eigenvalue of 1050.

\begin{figure}[!htbp]
\centering
\includegraphics[width=0.98\linewidth,height=.60\textheight,keepaspectratio]{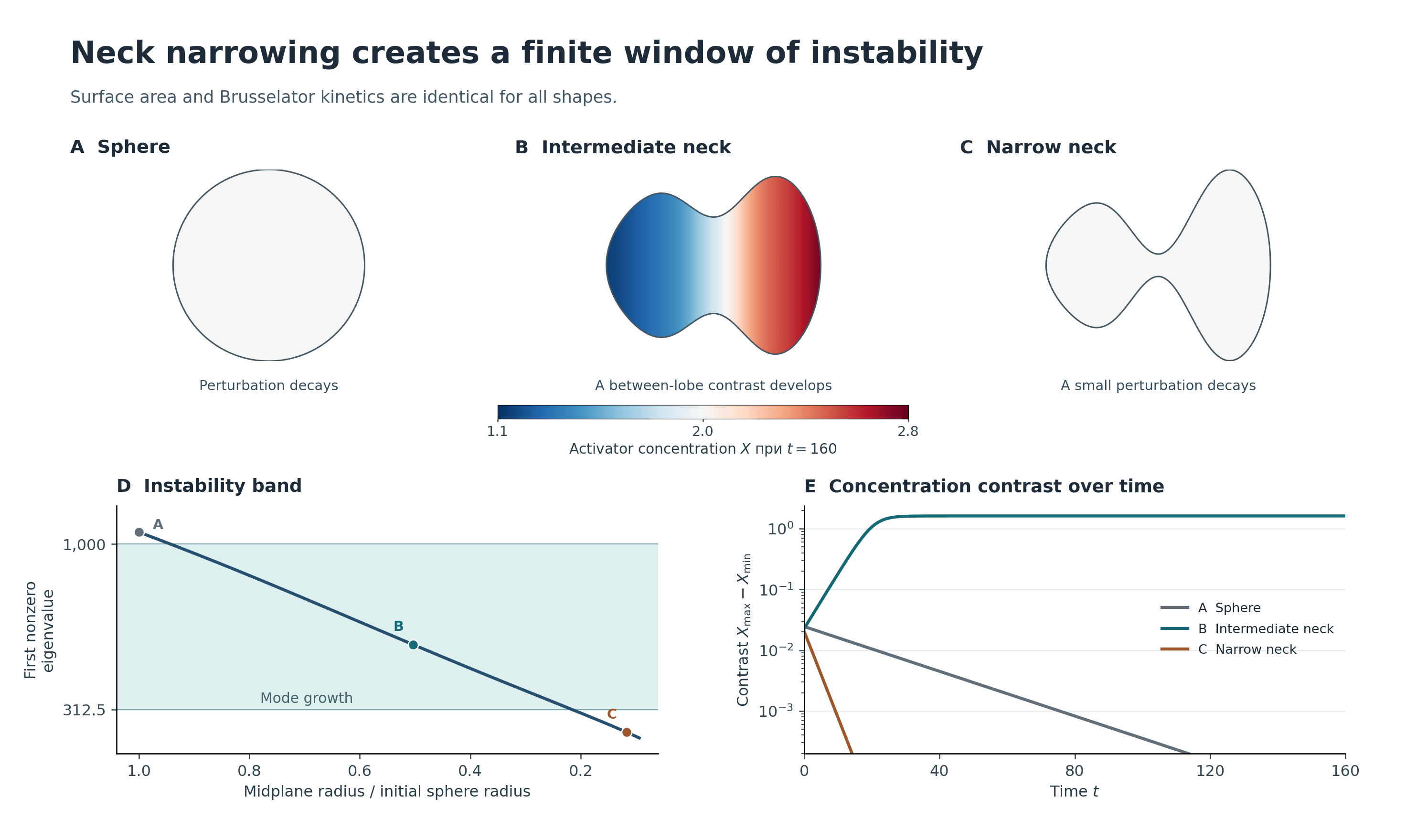}
\par\smallskip
\begin{minipage}{.98\linewidth}\small
\textbf{Figure 3. Neck narrowing first enables and then suppresses an axial mode.} (A--C) Activator profiles at \(t=160\) for three static shapes with common area and kinetics. (D) First nonzero eigenvalue versus the normalized midplane radius. Shading identifies the instability band. (E) Concentration range over time from small axial perturbations. Times in this figure are local to the fixed-shape integrations.
\end{minipage}
\end{figure}

\subsection{Regional growth switches the patterned lobe}\label{regional-growth-switches-the-patterned-lobe}

The two doubling protocols produce different concentration histories as the neck forms (Fig. 4). The largest sampled value of the right-minus-left mean contrast is about \(+1.44\) under preferential left growth. In the uniform protocol, the sampled contrast reaches about \(-1.38\). The two contrasts become small after deformation stops. A late dipole develops around the circumference of the right lobe after uniform scaling and around that of the preferentially enlarged left lobe after regional growth. The latter lobe occupies about 66.7\% of final area.

\begin{figure}[!htbp]
\centering
\includegraphics[width=0.98\linewidth,height=.60\textheight,keepaspectratio]{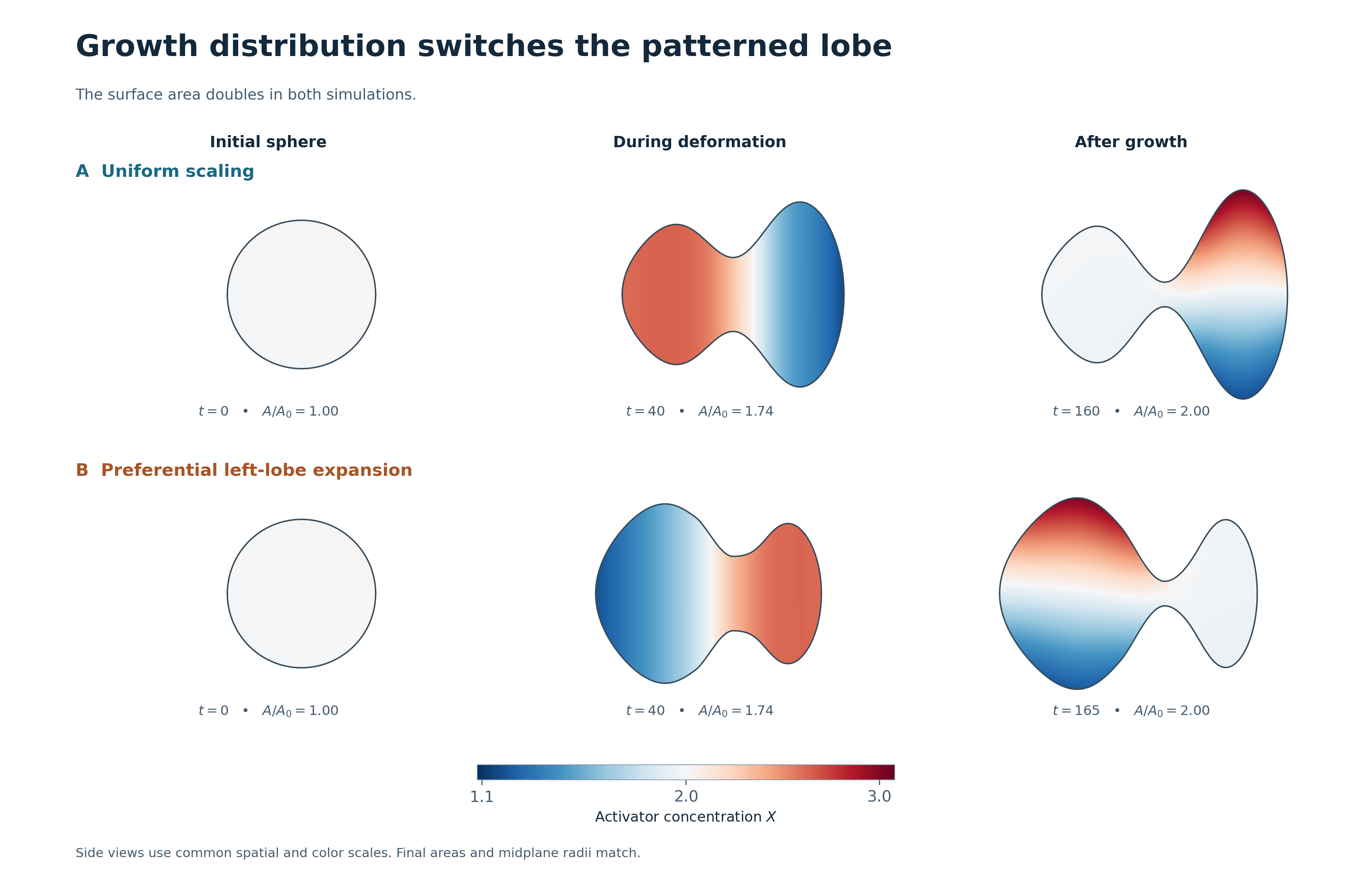}
\par\smallskip
\begin{minipage}{.98\linewidth}\small
\textbf{Figure 4. Pattern localization switches when the spatial distribution of growth changes.} Each row shows the same trajectory at three stages. (A) Uniform scaling places the late azimuthal dipole in the reference larger right lobe. (B) Preferential expansion places it in the left lobe. At the endpoints, area and midplane radius match. Side views have common spatial and color scales. Values of intermediate time and area are rounded. The late panels are sampled at \(t=160\) and \(t=165\), respectively.
\end{minipage}
\end{figure}

\begin{table}[!htbp]
\centering\small
\begin{tabular}{@{}lrrrr@{}}
\toprule
Growth protocol & $A/A_0$ & Time & Left RMS & Right RMS\\
\midrule
Constant area & 1 & 210 & $<0.001$ & $<0.001$\\
Uniform increase & 1.5 & 380 & 0.0042 & 0.2640\\
Uniform doubling & 2 & 160 & 0.0111 & 0.5493\\
Preferential left expansion & 2 & 165 & 0.5231 & 0.0124\\
Uniform doubling, equal diffusivities & 2 & 140 & $<0.001$ & $<0.001$\\
\bottomrule
\end{tabular}
\par\medskip
\begin{minipage}{.98\linewidth}\small
\textbf{Table 1. Late within-lobe contrast in the evolving-surface simulations.} All protocols shown form a neck over \(T=60\). The endpoint is then held fixed. Angular RMS is the area-weighted standard deviation around the azimuthal mean at each material latitude. Evaluation times differ to capture the slower near-threshold run.
\end{minipage}\end{table}

In the uniform doubling calculation 99.979\% of integrated angular variance lies in the right lobe. In the preferential growth calculation 99.972\% lies in the left lobe. In both cases \(m=1\) accounts for approximately 99.3\% of the integrated angular variance. Under refinement, the uniform-doubling RMS in the patterned lobe changes from 0.55378 to 0.54928. The normalized difference is approximately 0.8\%. The late localization also appears in the auxiliary preferential growth run in which the midplane radius is left unconstrained.

\subsection{The transition during growth and the late instability have different signatures}\label{the-transition-during-growth-and-the-late-instability-have-different-signatures}

The angular contrast first exceeds 0.1 at the sampled times \(t=80\) for uniform doubling and approximately \(t=90\) for preferential doubling, after the shape stops changing at \(t=60\) (Fig. 5). At a 1.5-fold increase the same threshold is reached only at \(t=290\) in the finer, longer simulation. These crossing times describe the particular seed amplitude, geometry schedule, and discretization used here.

With constant total area during neck formation, a substantial between-lobe contrast develops transiently and then decays. Equal diffusivities also yield a small transient mean contrast in the growing case, followed by relaxation to uniformity without a detectable angular pattern. Thus late angular contrast and early differences in lobe means distinguish the two responses in these controls. Faster and slower uniform doubling reach closely matching late RMS values at the same numerical resolution. Uniform growth of a sphere yields a dipolar pattern without preferential confinement to a lobe.

\begin{figure}[!htbp]
\centering
\includegraphics[width=0.98\linewidth,height=.60\textheight,keepaspectratio]{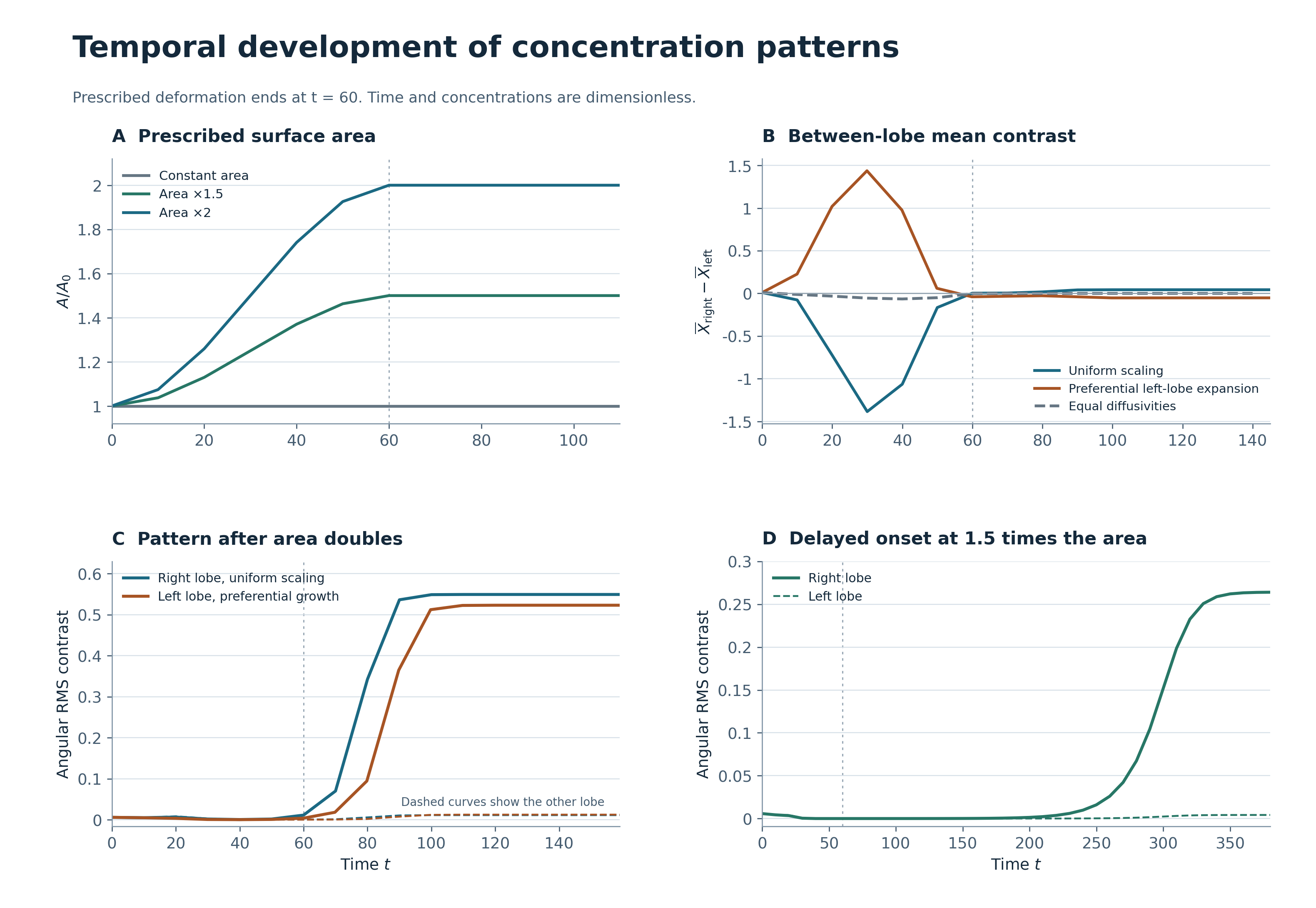}
\par\smallskip
\begin{minipage}{.98\linewidth}\small
\textbf{Figure 5. Growth separates the transient contrast from late angular patterning.} (A) Relative area in the main uniform protocols. The preferential doubling protocol follows the same area trajectory as uniform doubling. (B) Signed difference of mean activator between lobes. (C) Angular RMS in the favored lobes for the two doubling protocols. Dashed curves show the other lobe in each run. (D) Delayed onset under 1.5-fold uniform scaling. Vertical markers indicate the end of prescribed deformation.
\end{minipage}
\end{figure}

On the fixed narrow-neck shape the first azimuthal eigenvalue is approximately 1429. With uniform area scaling it is approximately 953 at \(H=1.5\) and 715 at \(H=2\). The first axial eigenvalue is about 109 at \(H=2\), below the lower band edge. For preferential growth at \(H=2\), the lowest azimuthal eigenvalue is approximately 743 on the finer finite-volume grid. More than 99.98\% of the squared norm of this eigenfunction is in the left lobe. In that geometry the second axial mode is near the upper band edge, at approximately 1009. Fixed-shape spectra thereby account for the dominant late within-lobe mode in both protocols, while the time integrations capture the preceding changes in mean concentration (Fig. 6).

\begin{figure}[!htbp]
\centering
\includegraphics[width=0.98\linewidth,height=.60\textheight,keepaspectratio]{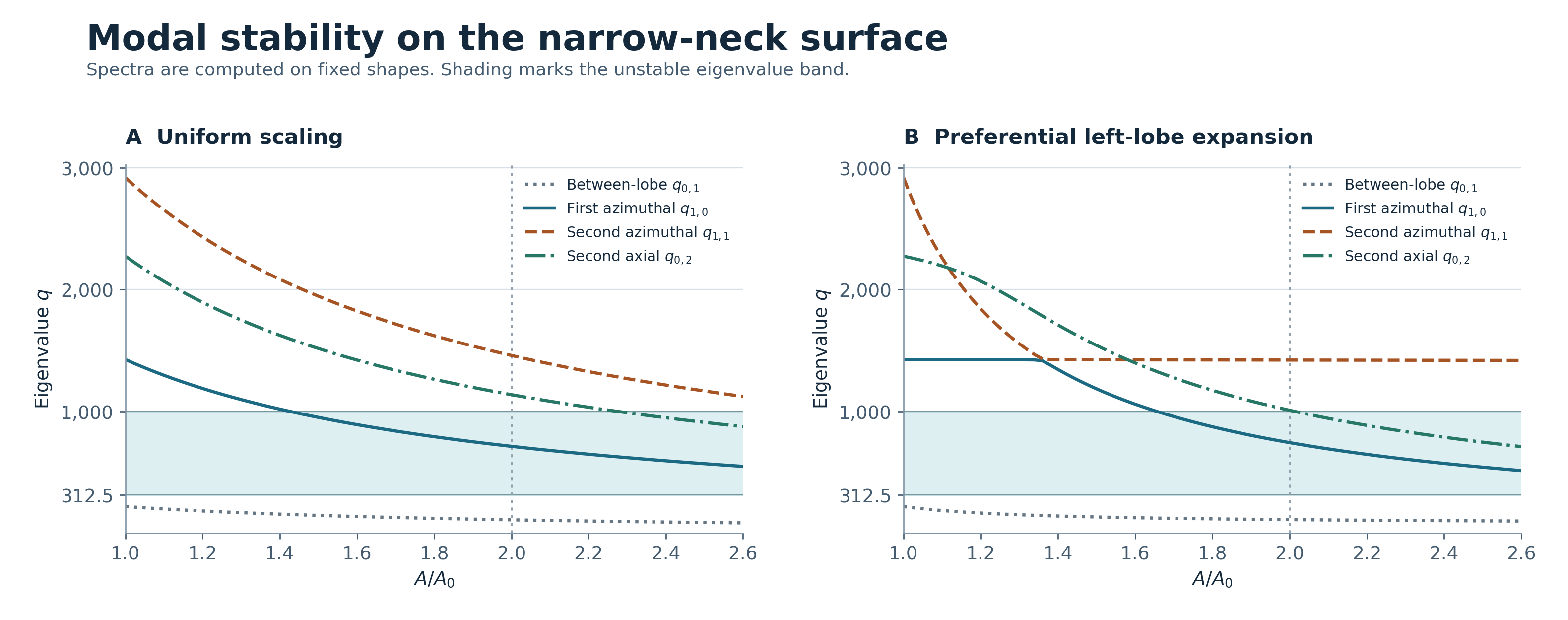}
\par\smallskip
\begin{minipage}{.98\linewidth}\small
\textbf{Figure 6. The unstable band selects a within-lobe mode on the final shape.} Spectra on narrow-neck shapes are computed with the surface held fixed at each value of \(H\). (A) Uniform scaling. (B) Preferential expansion with midplane radius matched to uniform scaling. The first subscript is azimuthal order, and the second is the within-sector index starting at zero. The constant mode is omitted. Shading shows \(312.5<q<1000\). Vertical markers show \(H=2\). Additional crossings at larger areas are linear predictions.
\end{minipage}
\end{figure}

\subsection{A local fold sustains a traveling contractile pattern}\label{a-local-fold-sustains-a-traveling-contractile-pattern}

Under a uniform Fog input, the coupled front advanced from 20.2 to 76.5\,\(\mu\mathrm{m}\) in 26 min (Fig. 7). Over the measurement interval its speed was 2.202\,\(\mu\mathrm{m}\)/min and the fitted MyoII decay length was 3.208\,\(\mu\mathrm{m}\). The half-internalized contour and the leading MyoII half-maximum advanced at 2.198 and 2.204\,\(\mu\mathrm{m}\)/min. This agreement makes the local activation wave and fold comparable in the reference simulation. Moving the seed center from 18 to 12 or 24\,\(\mu\mathrm{m}\) changed speed by less than 0.001\,\(\mu\mathrm{m}\)/min. No front appeared from a flat initial state. With \(F=0\) the seed persisted without sustained advance.

\begin{figure}[!htbp]
\centering
\includegraphics[width=0.98\linewidth,height=.60\textheight,keepaspectratio]{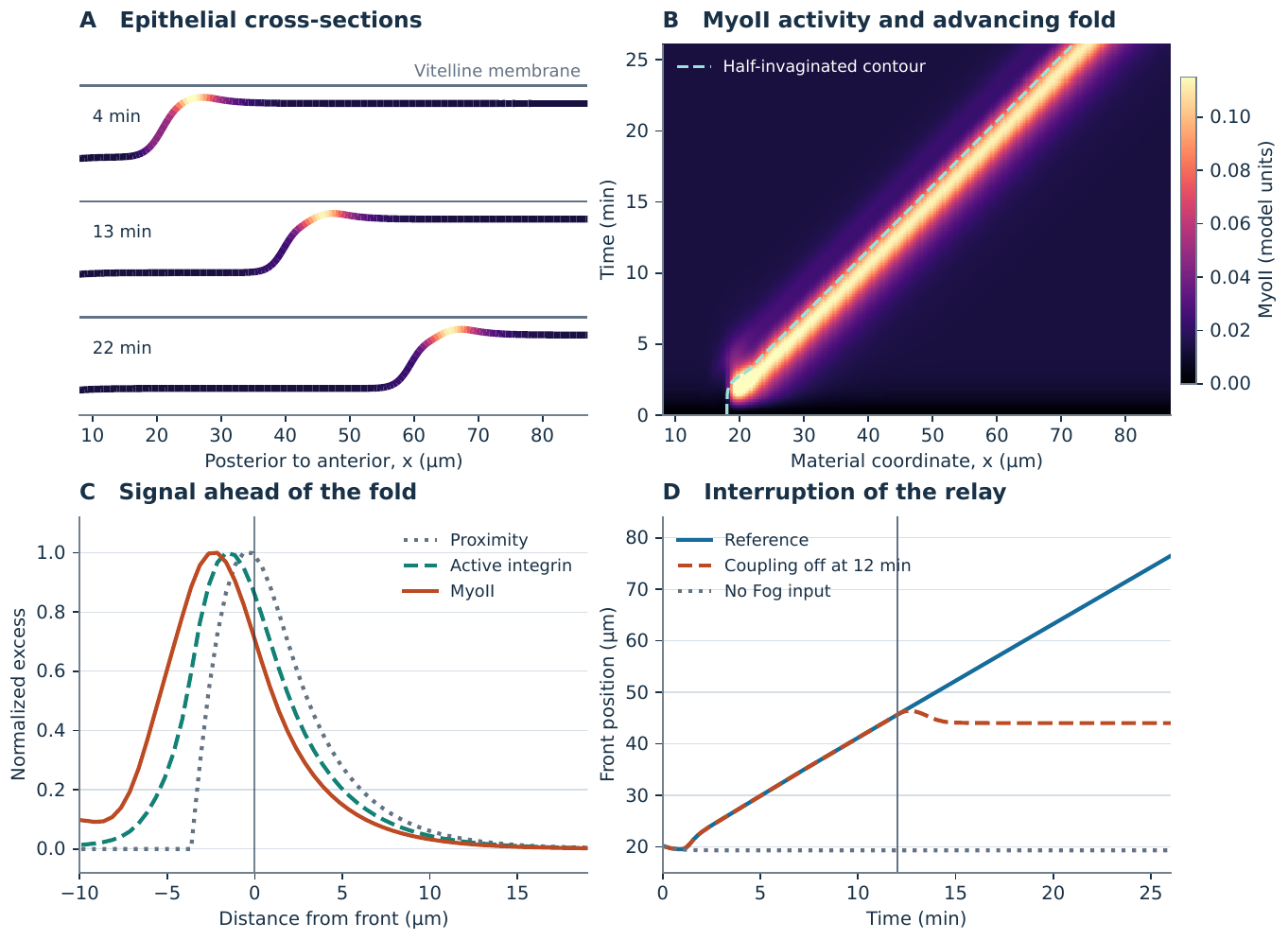}
\par\smallskip
\begin{minipage}{.98\linewidth}\small
\textbf{Figure 7. Coupled propagation in the posterior endoderm model.} (A) Longitudinal sections at three times, vertically offset. Color encodes MyoII on the scale in B. Each gray line represents the vitelline membrane. (B) Material kymograph with the \(u=0.5\) contour. (C) Proximity, active integrin and MyoII at 18 min, each scaled to its own maximum excess. Zero marks the \(u=0.10\) front. (D) Trajectories with continuous coupling, removal of the proximity signal at 12 min, or no Fog input.
\end{minipage}
\end{figure}

Setting \(C=0\) after 12 min stopped forward motion. The leading contour retreated from 45.6 to 44.0\,\(\mu\mathrm{m}\) by 26 min. Suppressing molecular surface diffusion left a moving front at 2.245\,\(\mu\mathrm{m}\)/min. Removing metric effects from molecular transport while retaining proximity raised the speed to 2.416\,\(\mu\mathrm{m}\)/min. Thus the geometric displacement and local recruitment can sustain propagation with equal or zero molecular diffusivities. Mechanical coupling remains in both controls. Propagation also persisted on a patch with a transversely corrugated seed (Fig. S2).

\subsection{Changing clearance isolates a geometric input to signaling}\label{changing-clearance-isolates-a-geometric-input-to-signaling}

M0 produced no spatial contrast. Prescribing the moving reference surface without proximity sensing (M1) gave a peak excess of only \(4.92\times10^{-5}\) ahead of the fold. Restoring proximity in the reference replay (M2) recovered the coupled trajectories to numerical precision, as expected. Moving the membrane away by 0.50\,\(\mu\mathrm{m}\) in this replay reduced the peak of the mean leading profile from 0.0700 to 0.00339 model units, a 95.1\% reduction (Fig. 8A). The transport operator, surface dilation and front trajectory were identical in these replays.

With feedback restored (M3), the same increase in clearance reduced the front speed from 2.20 to 0.26\,\(\mu\mathrm{m}\)/min. A 1\,\(\mu\mathrm{m}\) offset stopped sustained motion (Fig. 8B). These offsets probe the assumed proximity law. Their numerical thresholds depend on the chosen resting gap and displacement kernel.

\subsection{The reference model accelerates under enhanced signaling}\label{the-reference-model-accelerates-under-enhanced-signaling}

Mundhe et al.~(2026, Fig. 3f,i) found that the MyoII decay length increased from 3.18 to 5.26\,\(\mu\mathrm{m}\) with increased Fog expression and from 2.96 to 5.48\,\(\mu\mathrm{m}\) under \emph{gprk2} RNAi. These comparisons have separate controls. The experimental fold changes are 1.65 and 1.85. In the model, doubling \(F\) gave 3.25\,\(\mu\mathrm{m}\) and halving \(k\) gave 3.27\,\(\mu\mathrm{m}\), corresponding to ratios of 1.013 and 1.018 against the same simulated reference. The two simulated speeds increased to 3.48 and 3.45\,\(\mu\mathrm{m}\)/min. The reported invagination response was a slowdown in both cases (Mundhe et al., 2026, Discussion).

\begin{figure}[!htbp]
\centering
\includegraphics[width=0.98\linewidth,height=.60\textheight,keepaspectratio]{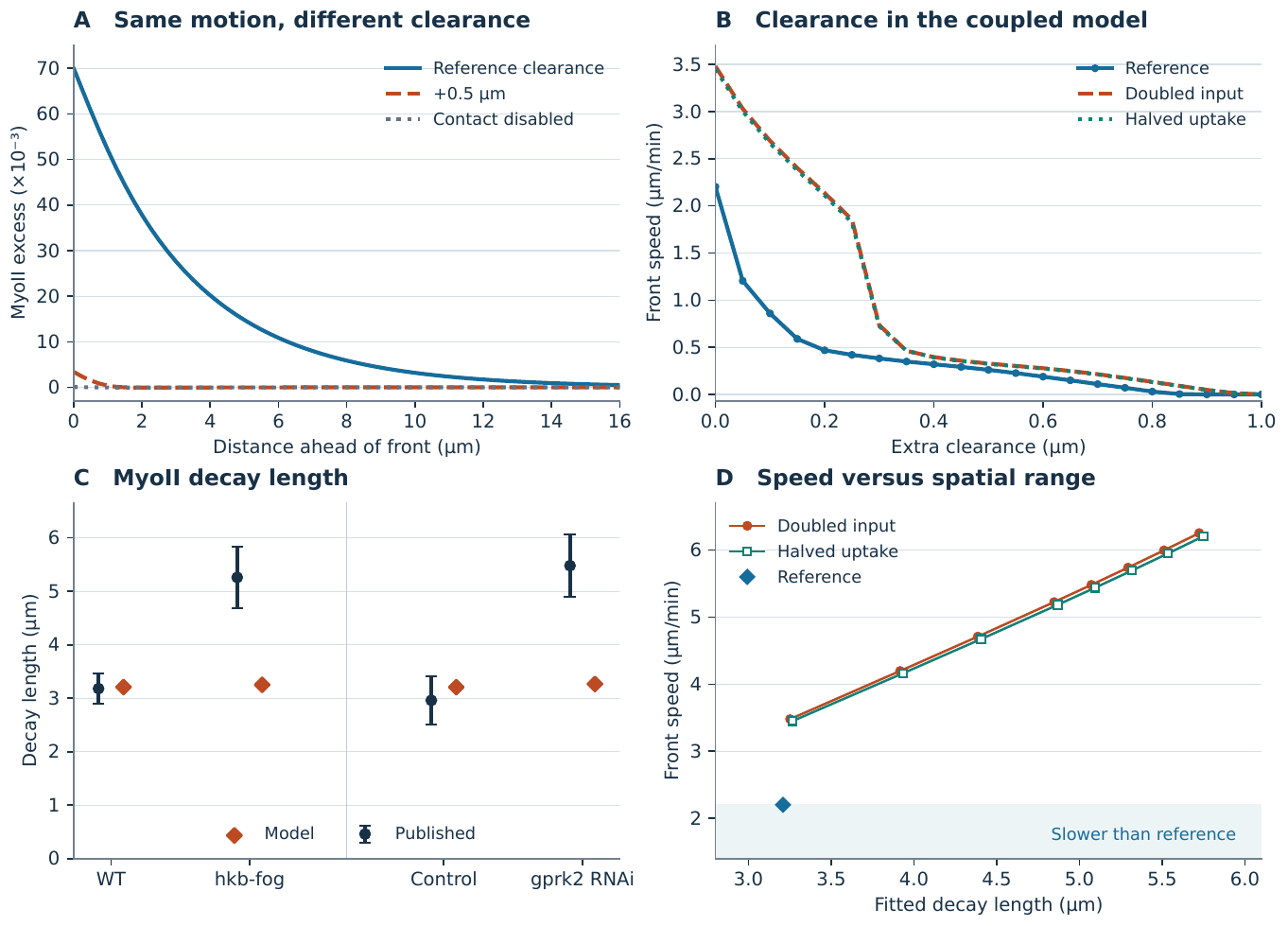}
\par\smallskip
\begin{minipage}{.98\linewidth}\small
\textbf{Figure 8. Effects of membrane clearance and Fog pathway perturbations.} (A) Leading MyoII excess on identical prescribed trajectories. The two low curves approach zero rapidly. (B) Feedback restored, with clearance varied in 0.05\,\(\mu\mathrm{m}\) steps. (C) Published means and reported plus/minus values from Mundhe et al.~(2026, Fig. 3f,i) alongside deterministic model values. The two control diamonds repeat one calculation. (D) Increasing \(L\) from 3.3 to 6\,\(\mu\mathrm{m}\) for each perturbation. The shaded region marks speeds below the simulated reference. The plotted points in D are simulations.
\end{minipage}
\end{figure}

The sign of the speed change persisted in all 21 distinct backgrounds of a one-parameter-at-a-time sensitivity analysis at zero offset. It also persisted on a finer grid. Increasing the reach \(L\) could bring the profile width close to either experimental value. With doubled input and \(L=5.5\,\mu\mathrm{m}\), the decay length was 5.29\,\(\mu\mathrm{m}\) and speed rose to 5.74\,\(\mu\mathrm{m}\)/min. With reduced uptake and \(L=5.75\,\mu\mathrm{m}\), the corresponding values were 5.53\,\(\mu\mathrm{m}\) and 5.95\,\(\mu\mathrm{m}\)/min (Fig. 8D). Varying reach alone in these runs therefore worsened the speed discrepancy.

Suppressing integrin activation (\(a=0\)) stopped sustained propagation both at default and reduced uptake. A small signal remained near the stationary seed. The published loss of profile expansion under combined integrin and uptake perturbation (Mundhe et al., 2026, Fig. 7) concerns a different readout. A stationary simulated profile cannot establish agreement with that observation.

\subsection{Adhesive resistance and recruitment have different effects on the wave}\label{adhesive-resistance-and-recruitment-have-different-effects-on-the-wave}

On a longitudinal section M4 retained the reference speed and length to three decimal places. The additional attachment fraction stayed below 0.001 in the reference measurement window. This near-invariance follows from the chosen threshold. With doubled Fog input, the fraction rose ahead of local folding and fell as the tissue moved inward (Fig. 9A). The leading and middle contours advanced at 1.754 and 1.773\,\(\mu\mathrm{m}\)/min. With halved uptake their speeds were 1.762 and 1.779\,\(\mu\mathrm{m}\)/min. The two fitted lengths were 5.397 and 5.399\,\(\mu\mathrm{m}\), respectively. Both profiles broadened by about 68\% and both leading speeds fell by about 20\% relative to the simulated reference. The percentage slowdown is a model output. Only its sign was compared with the published response.

\begin{figure}[!htbp]
\centering
\includegraphics[width=0.98\linewidth,height=.60\textheight,keepaspectratio]{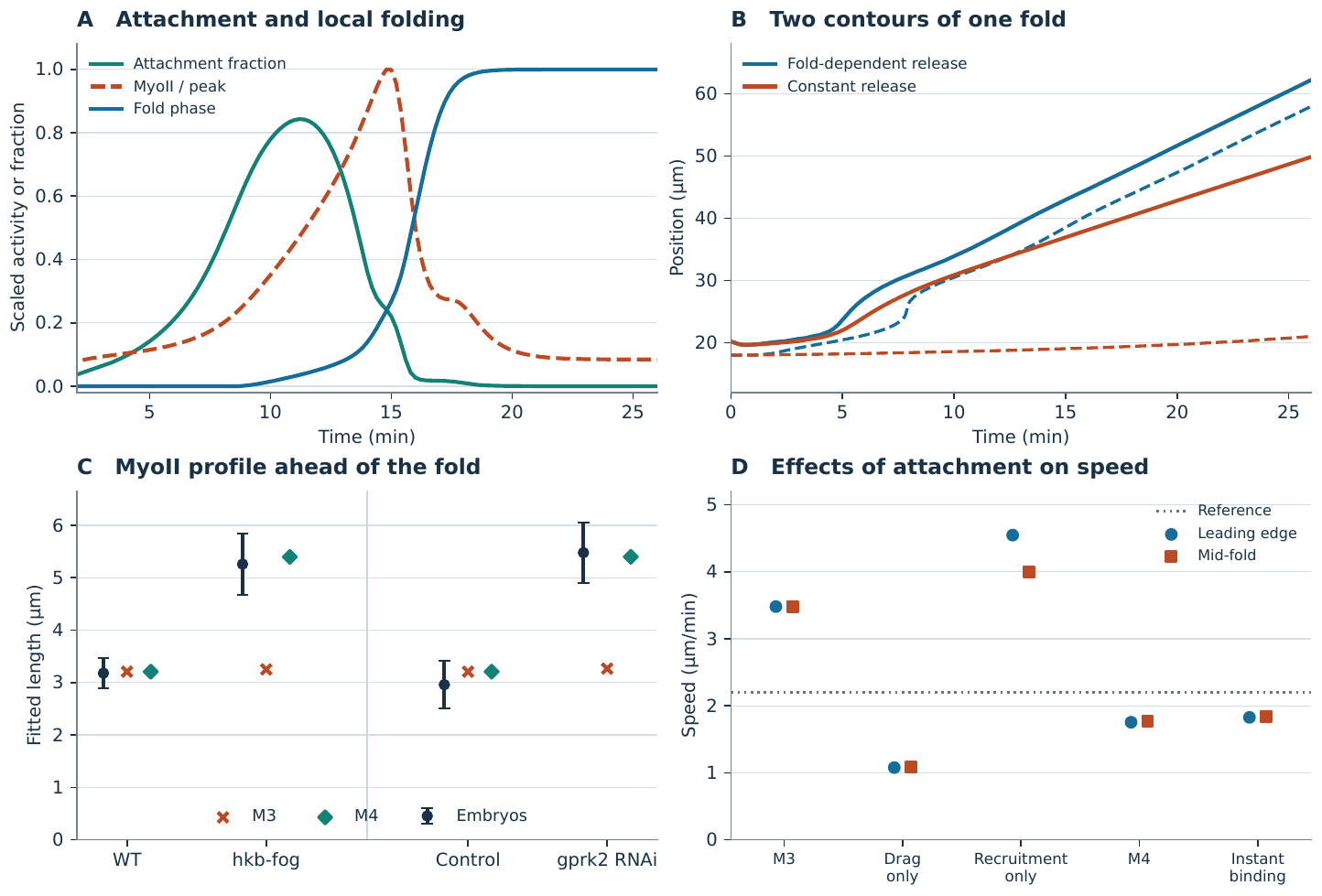}
\par\smallskip
\begin{minipage}{.98\linewidth}\small
\textbf{Figure 9. Two effects of attachment in a longitudinal section.} (A) Additional attachment, MyoII normalized to its local peak and fold phase at \(x=40.25\,\mu\mathrm{m}\). (B) Leading (solid) and middle (dashed) contours for fold-dependent or constant release. (C) MyoII decay lengths in M3, M4 and embryos. Published summaries and error bars follow Fig. 8C. (D) Separate effects of resistance and recruitment, with the unperturbed M4 leading speed indicated by a dotted line. Instant binding denotes local equilibrium of attachment and release. Panels A, B and D use doubled Fog input.
\end{minipage}
\end{figure}

Under doubled input, retaining only the additional drag reduced leading speed to 1.08\,\(\mu\mathrm{m}\)/min but gave a length of just 3.39\,\(\mu\mathrm{m}\). Retaining only additional recruitment gave 4.55\,\(\mu\mathrm{m}\)/min and 3.97\,\(\mu\mathrm{m}\). Both couplings contributed to the joint response at the selected parameter values. With constant release, the leading contour moved at 1.18\,\(\mu\mathrm{m}\)/min while the middle moved at only 0.16\,\(\mu\mathrm{m}\)/min (Fig. 9B). The distance between the contours reached 28.8\,\(\mu\mathrm{m}\) at 26 min, compared with 4.25\,\(\mu\mathrm{m}\) in M4. Thus the edge of a shallow deformation can advance while little tissue reaches the middle phase of internalization.

Replacing the dynamic attachment fraction by its instantaneous equilibrium gave 1.83\,\(\mu\mathrm{m}\)/min and 5.81\,\(\mu\mathrm{m}\) with doubled input, and 1.83\,\(\mu\mathrm{m}\)/min and 5.82\,\(\mu\mathrm{m}\) with reduced uptake. Both changes retained their observed direction. These results distinguish the contribution of coupling from the evidence for a finite attachment time.

\subsection{Agreement in profile width leaves other observables unresolved}\label{agreement-in-profile-width-leaves-other-observables-unresolved}

The leading MyoII excess at \(d=0\) increased 2.44-fold for each perturbation in M4. The corresponding published fluorescence ratios are 2.82 for increased Fog and 1.47 for reduced uptake (Mundhe et al., 2026, Fig. 3d--i). Reporter intensities and simulated excess activities have different backgrounds and normalizations. Even as a relative comparison, the model fails to separate the two amplitude responses. The two interventions have the same resting receptor activity \(b_0=0.5\) ahead of the fold because they preserve the same \(F/k\) ratio. Their receptor relaxation rates differ. The similarity of the outputs therefore reflects a limitation of these perturbation proxies.

All 14 single-parameter variations around M4 retained broader profiles and slower motion of both contours than their own controls under both perturbations. In a wider grid only 13 of 27 combinations met all of these directional criteria (Supplementary Methods S3). A sweep of Fog supply showed a nonmonotonic response. At \(F=1.10\) the leading speed reached 2.35\,\(\mu\mathrm{m}\)/min, fell to 1.59 at \(F=1.40\), and rose to 1.75 at \(F=2\). The small initial increase depended on the threshold for additional attachment (Fig. S3A,B).

\subsection{A transverse deformation changes the comparison}\label{a-transverse-deformation-changes-the-comparison}

On a sheet with an initially corrugated fold, the mean leading speed over 13--26 min fell from 2.04 to 1.76\,\(\mu\mathrm{m}\)/min with doubled input. Over the same interval, the mean speed of the middle contour increased from 1.69 to 1.78\,\(\mu\mathrm{m}\)/min. The two directions persisted on a finer longitudinal grid. Over 26--45 min the mean leading speed in the reference sheet fell to 1.32\,\(\mu\mathrm{m}\)/min, below 1.77\,\(\mu\mathrm{m}\)/min with doubled input (Fig. S3C,D). The reference section, in contrast, maintained a speed of 2.19\,\(\mu\mathrm{m}\)/min over 30--55 min. A straight seed and a seed with 1\,\(\mu\mathrm{m}\) amplitude both retained the slowdown over 26--45 min. With 3\,\(\mu\mathrm{m}\) amplitude the reference fold advanced more slowly than the perturbed fold in that window (Fig. 10). On the finer transverse grid, doubling the input changed late leading speed by -0.41 and +0.46 micrometers per minute at initial amplitudes of 1 and 3 micrometers, respectively. Much of this reversal arose from a fall in reference speed. The perturbed speeds differed by less than 0.01 micrometers per minute across these two shapes. This comparison does not locate a critical amplitude or establish a biological transition.

\begin{figure}[!htbp]
\centering
\includegraphics[width=0.98\linewidth,height=.60\textheight,keepaspectratio]{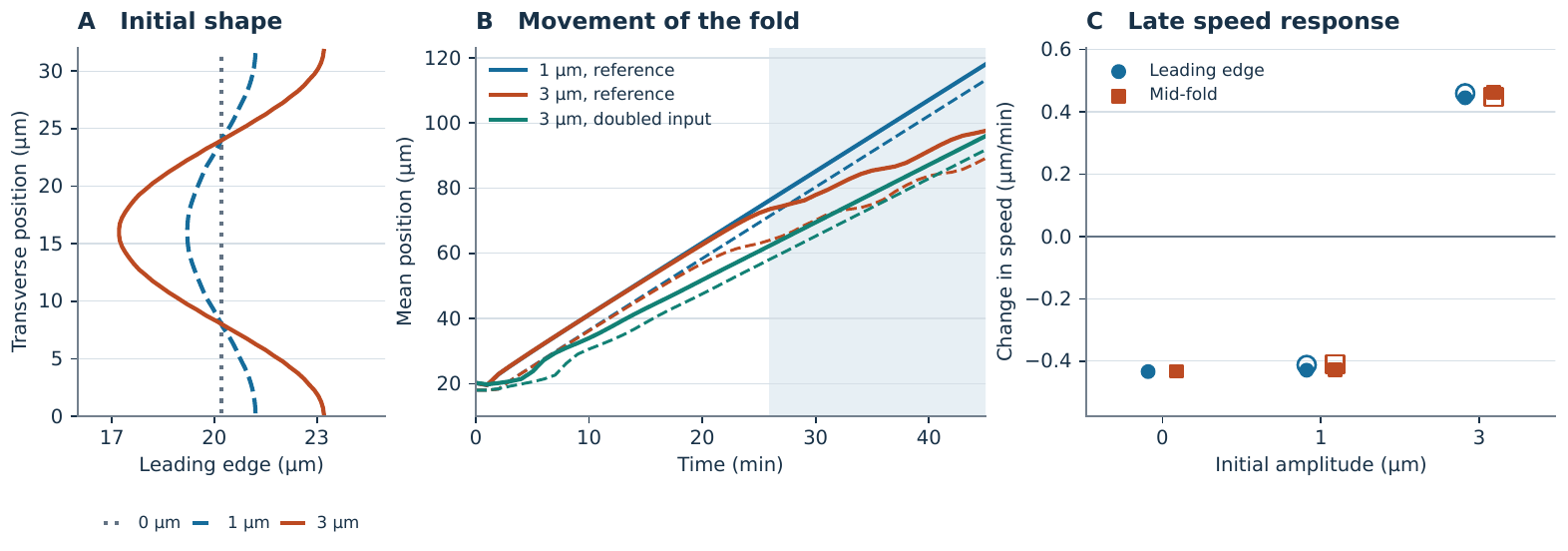}
\par\smallskip
\begin{minipage}{.98\linewidth}\small
\textbf{Figure 10. The initial transverse shape can change the sign of the response.} (A) Initial leading contours, with amplitudes measured from the mean position. (B) Mean leading (solid) and middle (dashed) positions for selected trajectories. Shading marks 26--45 min. (C) Speed with doubled input minus its matched reference in this interval. Filled symbols show the standard grid. Open symbols show a finer transverse grid for the two corrugated seeds. Positive values indicate faster motion under doubled input.
\end{minipage}
\end{figure}

\FloatBarrier
\section{Discussion}\label{discussion}

\subsection{Geometry couples shape, size, and regional growth}\label{geometry-couples-shape-size-and-regional-growth}

The three geometry families resolve different aspects of pattern selection. Equal-area spheroids show that shape can change the direction of the growing dipole without changing total area, topology, or average Gaussian curvature. A narrowing neck creates a weakly coupled axial mode whose eigenvalue passes through a finite instability interval. An increase in area then brings azimuthal variation within a lobe into the band. This sequence links a change in connectivity to a change in the spatial scale of the pattern.

The competing growth protocols constrain total area and midplane radius. They also change the distribution of area and the detailed geometry of the lobes and neck. Our result therefore concerns the net effect of these geometric changes in the two prescribed protocols. Measuring a single neck diameter would miss that effect. The time integrations include local dilution, reactions, and surface diffusion, while the spectrum of the final geometry helps explain where a persistent angular pattern can form. The resolution check for uniform doubling supports the late pattern amplitude in that protocol. A broader sweep over growth laws, numerical resolutions, and perturbation phases would help quantify the sensitivity of onset times and localization.

\subsection{A testable geometry-to-pattern step in gastrulation}\label{a-testable-geometry-to-pattern-step-in-gastrulation}

The asymmetric geometry is motivated by invagination in a continuous epithelium. Amphioxus gastrulation proceeds through flattening at the vegetal pole, inward movement of the mesendoderm, and later approach of the invaginated sheet to the outer ectoderm (Holland \& Onai, 2012; Bertrand et al., 2021). The two lobes represent surface regions joined near a blastopore-like neck. Here both lobes are drawn outward, and the model considers intrinsic surface transport with prescribed motion. The simulated area increases are dimensionless design choices. The calculations establish a mechanism in an idealized geometry and motivate measurements in an embryo.

A test could track outer and invaginating epithelial regions in registered 3D time series. For each region, measurements should record material area change, detailed neck geometry, and a spatial reporter. Early differences in region means and later within-region variation are distinct readouts. Surface diffusion, exchange with the surrounding volume, and geometric dilution could be compared using the same measured deformation. The pattern--form models of Spirov (1993, 1998) suggest the reciprocal step of this program, in which pattern alters subsequent tissue mechanics. The closed-surface benchmark isolates the first step. The fly model implements both directions of coupling.

\subsection{What sets the width of a contractile wave?}\label{what-sets-the-width-of-a-contractile-wave}

The two systems distinguish three geometric influences on pattern. A change in the surface metric can select a growing spatial mode, a change in local area can transiently redistribute a surface density, and a change in clearance can modify reactions at a given metric. The last mechanism drives most of the leading signal in our replay experiment. The fly wave needs no differential diffusion. It also depends on a directional displacement kernel and a sustained Fog supply. Its direction and the existence of an anterior interaction scale are built into the model.

The leading edge of M3 explains why the reference width is easy to reproduce. Where local internalization is negligible, the imposed displacement decays approximately as \(\exp(-d/L)\) with distance \(d\) ahead of the front. The linearized response inherits this scale when its intrinsic relaxation modes decay faster (Supplementary Methods S2). More Fog can therefore advance the local threshold crossing without appreciably changing the spatial decay. In this regime the simulated width largely measures the assumed reach. Agreement at a single reference state provides little evidence about the mechanism.

\subsection{What can be inferred about adhesion?}\label{what-can-be-inferred-about-adhesion}

Mundhe et al.~(2026) linked reduced invagination speed to stronger adhesion and slower release, building on direct observations of adhesion dynamics (Collinet et al., 2024). The model offers a way to distinguish the consequences of recruitment and resistance. A large spatial response with little change in progression is possible when adhesive resistance restrains internalization. Rapid equilibration also gives a broader and slower longitudinal wave, so these two observables alone cannot identify the attachment lifetime. The model uses a common release law in all conditions. Its success in a section does not establish that increased Fog changes a microscopic off-rate.

The distinction between the near-front profile and its distant tail is also informative. The term \(p\) saturates where adhesive recruitment is strong. For a sufficiently small \(i\) and \(b_0>b_c\), the leading source for \(p\) is proportional to \(i\). This permits a broad near-front response with a shorter tail. In M4, the fit over 0--30\,\(\mu\mathrm{m}\) shifted from 3.21 to 5.40\,\(\mu\mathrm{m}\) under doubled input, whereas a log-linear estimate over 10--18\,\(\mu\mathrm{m}\) shifted from 3.26 to 3.53\,\(\mu\mathrm{m}\). The fitted profile length is sensitive to where the origin is placed. Future comparisons should register the position of the fold, measure the interval from local attachment to release, and compare the two contour speeds along individual material trajectories.

\subsection{Biological scope and limitations}\label{biological-scope-and-limitations}

In \emph{Drosophila}, measurements of Bicoid RNA and protein distributions (Spirov et al., 2009) and positional precision across maternal, gap and pair-rule patterns (Spirov \& Holloway, 2003) document regulatory structure present before folding. Here the seed represents an already initiated posterior fold. We do not infer that the segmentation patterns trigger it. There is also evidence for mechanical control of gene expression in the anterior digestive primordium (Farge, 2003; Desprat et al., 2008). The posterior model addresses faster recruitment of contractile activity. It makes no assumption about mechanically induced transcription in this tissue.

A surface graph with fixed projected coordinates cannot overturn or describe cell rearrangement. The model treats proximity as a signal across a finite gap and omits stress balance and free ligand transport. Registered embryo geometries and flow maps could constrain these assumptions (Streichan et al., 2018; Lefebvre et al., 2026). Group summaries drawn from studies with different definitions of the front cannot identify molecular rate constants.

Matched area and neck radius can conceal opposite patterns of localization. Similarly, two contours on one sheet can indicate opposite speed responses. A test of pattern--form feedback therefore requires measurements of local geometry alongside the molecular profile.

\section*{Data and code availability}\label{data-and-code-availability}

The arXiv ancillary files contain the simulation and plotting code, parameters, 30 reference files and a table of published measurements with source locations. The script \texttt{reproduce.py} regenerates the simulated fields and checks the numerical results. All geometries are synthetic.

\section*{Use of generative AI}
The author formulated the biological question and directed the study. OpenAI ChatGPT (Work mode) assisted with literature searches, model formulation, parameter exploration, writing and running the simulation and verification code, numerical analysis, figure preparation and manuscript drafting and revision. The author takes responsibility for the scientific content.

\clearpage
\section*{References}
\begingroup\fontsize{9.5}{10.8}\selectfont
\setlength{\parindent}{0pt}
\setlength{\parskip}{3pt}
\everypar{\hangindent=1.3em}

Bailles, A., Collinet, C., Philippe, J.-M., Lenne, P.-F., Munro, E., \& Lecuit, T. (2019). Genetic induction and mechanochemical propagation of a morphogenetic wave. \emph{Nature}, 572, 467--473. \url{https://doi.org/10.1038/s41586-019-1492-9}

Bertrand, S., Carvalho, J. E., Dauga, D., Matentzoglu, N., Daric, V., Yu, J.-K., Schubert, M., \& Escrivá, H. (2021). The Ontology of the Amphioxus Anatomy and Life Cycle (AMPHX). \emph{Frontiers in Cell and Developmental Biology}, 9, 668025. \url{https://doi.org/10.3389/fcell.2021.668025}

Collinet, C., Bailles, A., Dehapiot, B., \& Lecuit, T. (2024). Mechanical regulation of substrate adhesion and de-adhesion drives a cell-contractile wave during Drosophila tissue morphogenesis. \emph{Developmental Cell}, 59, 156--172.e7. \url{https://doi.org/10.1016/j.devcel.2023.11.022}

Desprat, N., Supatto, W., Pouille, P.-A., Beaurepaire, E., \& Farge, E. (2008). Tissue deformation modulates Twist expression to determine anterior midgut differentiation in Drosophila embryos. \emph{Developmental Cell}, 15, 470--477. \url{https://doi.org/10.1016/j.devcel.2008.07.009}

Farge, E. (2003). Mechanical induction of Twist in the Drosophila foregut/stomodeal primordium. \emph{Current Biology}, 13, 1365--1377. \url{https://doi.org/10.1016/S0960-9822(03)00576-1}

Holland, L. Z., \& Onai, T. (2012). Early development of cephalochordates (amphioxus). \emph{WIREs Developmental Biology}, 1, 167--183. \url{https://doi.org/10.1002/wdev.11}

Krause, A. L., Ellis, M. A., \& Van Gorder, R. A. (2019). Influence of curvature, growth, and anisotropy on the evolution of Turing patterns on growing manifolds. \emph{Bulletin of Mathematical Biology}, 81, 759--799. \url{https://doi.org/10.1007/s11538-018-0535-y}

Krause, A. L., Gaffney, E. A., Maini, P. K., \& Klika, V. (2021). Modern perspectives on near-equilibrium analysis of Turing systems. \emph{Philosophical Transactions of the Royal Society A}, 379, 20200268. \url{https://doi.org/10.1098/rsta.2020.0268}

Krause, A. L., Gaffney, E. A., Jewell, T. J., Klika, V., \& Walker, B. J. (2024). Turing instabilities are not enough to ensure pattern formation. \emph{Bulletin of Mathematical Biology}, 86, 21. \url{https://doi.org/10.1007/s11538-023-01250-4}

Lefebvre, M. F., Jain-Sharma, V., Claussen, N., Mitchell, N. P., Raich, M. K., Gustafson, H. J., Streichan, F. E., Bausch, A. R., \& Streichan, S. J. (2026). DynamicAtlas: a morphodynamic atlas for Drosophila development. \emph{Nature Methods}, 23, 260--270. \url{https://doi.org/10.1038/s41592-025-02897-8}

Mundhe, G., Dunsing-Eichenauer, V., Philippe, J.-M., Da Silva, É., Collinet, C., \& Lecuit, T. (2026). Spatial patterning of contractility by a self-organized mechanogen activity gradient underlies Drosophila gastrulation. \emph{Nature Communications}, 17, 1721. \url{https://doi.org/10.1038/s41467-026-68418-z}

Spirov, A. V. (1993). The change of initial symmetry in the pattern-form interaction model of sea urchin gastrulation. \emph{Journal of Theoretical Biology}, 161(4), 491--504. \url{https://doi.org/10.1006/jtbi.1993.1069}

Spirov, A. V. (1998). Game of morphogenesis: what can we learn from the pattern-form interplay models? \emph{International Journal of Bifurcation and Chaos}, 8(5), 991--1001. \url{https://doi.org/10.1142/S0218127498000802}

Spirov, A. V., \& Boinovich, M. M. (1985). On the diffusion instability of a system of reagents distributed over a surface of arbitrary curvature. \emph{Zhurnal Fizicheskoi Khimii}, 59(9), 2277--2282. In Russian.

Spirov, A., Fahmy, K., Schneider, M., Frei, E., Noll, M., \& Baumgartner, S. (2009). Formation of the bicoid morphogen gradient: an mRNA gradient dictates the protein gradient. \emph{Development}, 136(4), 605--614. \url{https://doi.org/10.1242/dev.031195}

Spirov, A. V., \& Holloway, D. M. (2003). Making the body plan: precision in the genetic hierarchy of Drosophila embryo segmentation. \emph{In Silico Biology}, 3(1--2), 89--100. \href{https://pubmed.ncbi.nlm.nih.gov/12762849/}{PMID 12762849}

Streichan, S. J., Lefebvre, M. F., Noll, N., Wieschaus, E. F., \& Shraiman, B. I. (2018). Global morphogenetic flow is accurately predicted by the spatial distribution of myosin motors. \emph{eLife}, 7, e27454. \url{https://doi.org/10.7554/eLife.27454}

Turing, A. M. (1952). The chemical basis of morphogenesis. \emph{Philosophical Transactions of the Royal Society B}, 237, 37--72. \url{https://doi.org/10.1098/rstb.1952.0012}

Van Gorder, R. A., Klika, V., \& Krause, A. L. (2021). Turing conditions for pattern forming systems on evolving manifolds. \emph{Journal of Mathematical Biology}, 82, 4. \url{https://doi.org/10.1007/s00285-021-01552-y}

Varea, C., Aragón, J. L., \& Barrio, R. A. (1999). Turing patterns on a sphere. \emph{Physical Review E}, 60, 4588--4592. \url{https://doi.org/10.1103/PhysRevE.60.4588}

\endgroup
\clearpage
\section*{Supplementary Methods S1}\label{supplementary-methods-s1}

\subsection{Spatial operators and fixed-shape benchmarks}\label{spatial-operators-and-fixed-shape-benchmarks}

For a spheroid of semiaxes \(r,r,sr\) and coordinate \(x=\cos\theta\), define \(W_s(x)=\sqrt{s^2+(1-s^2)x^2}\). The metric coefficients are \(r^2 W_s^2/(1-x^2)\) and \(r^2(1-x^2)\), with \(r^2=A_0/(2\pi\int W_s\,dx)\). In sector \(m\), the quadratic form for the Laplace--Beltrami operator has differential weight \((1-x^2)/W_s\), multiplicative weight \(m^2W_s/(1-x^2)\), and mass weight \(r^2W_s\). The reported low eigenvalues use 24 basis functions per sector and 180 quadrature nodes. At \(s=1\), differentiating the dipole Rayleigh quotients at fixed area yields slopes \(-560\) (polar) and \(280\) (equatorial).

For the dynamical two-lobed family let \(B=Vf_c\) and define

\[
E^2=\left((1-x^2)B'-xB\right)^2+(1-x^2)V^2.
\]

The area density is \(\rho=a_g^2BE\). The meridional and azimuthal operator weights are \(k=(1-x^2)B/E\) and \(h=E/[(1-x^2)B]\). For uniform scaling \(a_g^2\) is determined by integrating the area density. For preferential growth it is fixed to the scale of the reference shape at \(A_0\), and 24 bisection steps for \(\beta\) on \([0,3]\) enforce the target area. The angular sector \(m\) adds \(m^2h\) to the positive meridional stiffness operator. For the fixed-area benchmarks, the reported crossings were checked with 40, 56, and 78 Galerkin radial functions. Fixed-shape axisymmetric nonlinear integrations were checked with 24, 38, and 54 radial functions.

The polar-seeded spheroid trajectories use 26 axisymmetric eigenfunctions, with relative and absolute error tolerances \(2\times10^{-9}\) and \(2\times10^{-11}\). The starting activator modal coefficient is 0.01 and the inhibitor component follows the eigenvector of the leading reaction--diffusion eigenvalue. A stability check of the prolate near-stationary profile includes angular sectors \(m=0\) through 7, where the computed leading eigenvalues have negative real parts. This tests local stability in those resolved sectors.

The oblate integration compared \((\Delta t,N,M)=(0.10,12,6),(0.05,16,8),(0.025,20,11)\). The final run lasts to \(t=400\). It uses an equatorial seed with Fourier coefficient 0.005, the corresponding reaction--diffusion eigenvector, and two smaller perturbations of magnitude \(10^{-5}\) in the axisymmetric and second angular sectors. The refined late equatorial amplitude changes by less than \(10^{-8}\) between the two finer discretizations. The minimum and maximum concentrations are sampled on the quadrature grid.

\begin{figure}[!htbp]
\centering
\includegraphics[width=0.98\linewidth,height=.60\textheight,keepaspectratio]{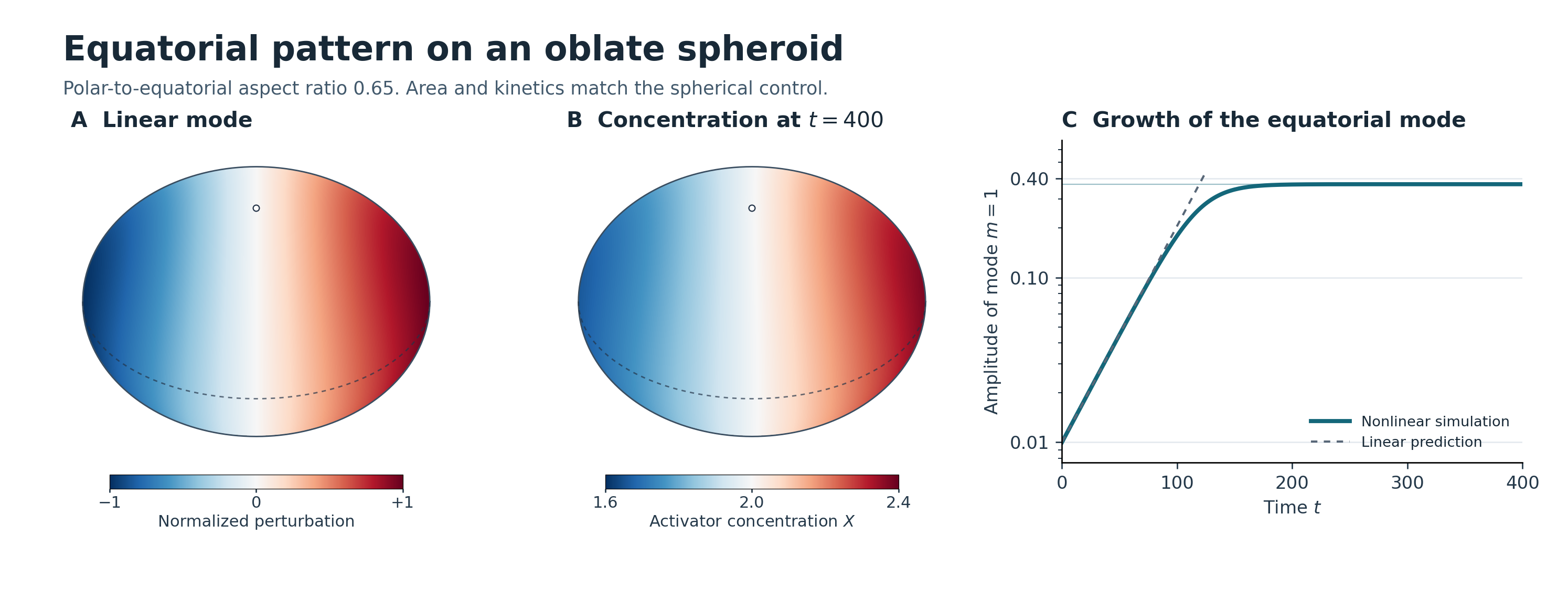}
\par\smallskip
\begin{minipage}{.98\linewidth}\small
\textbf{Figure S1. Equatorial dipole on a fixed oblate spheroid.} (A) Linear equatorial eigenfunction for \(s=0.65\) after orientation of the cosine seed. (B) Nonlinear activator concentration at \(t=400\). (C) Absolute equatorial activator coefficient and early linear growth prediction. In the surface projections the dashed line marks the equator and the point marks the pole.
\end{minipage}
\end{figure}

\subsection{Evolving-surface integration and verification}\label{evolving-surface-integration-and-verification}

The finite-volume area weight is \(W_{ii}=\rho(x_i)\Delta x\). Face transmissibility is \(k(x_{i+1/2})/\Delta x\), and the angular contribution to cell stiffness is \(m^2h(x_i)\Delta x\). Let \(Z^n=W^nU_m^n\) and \(R^n=W^n\widehat F_m^n\). The update for each species and retained harmonic is

\[
\left(\tfrac32 W^{n+1}+\Delta tD_UK_m^{n+1}\right)U_m^{n+1}
=2Z^n-\tfrac12Z^{n-1}+\Delta t\left(2R^n-R^{n-1}\right).
\]

Here \(K_m\) is the discrete positive stiffness and \(\widehat F_m\) the reaction coefficient for that harmonic. The discrete diffusion step is tridiagonal. The angular quadrature used for the evolving surfaces does not exactly project all cubic products onto the retained harmonics. The uniform-doubling refinement compares resolutions in latitude, azimuth, and time together. The azimuthal RMS in a lobe uses the weighted sum of \(u_{i,m}^2/2\) for \(m\geq1\), divided by lobe area before taking the square root.

With reactions disabled on a growing surface, the largest relative drift in integrated amount is below \(3\times10^{-13}\). The uniform and preferential protocols have matching discrete midplane radii at \(H=2\). In the fixed narrow-neck spectral check the first azimuthal eigenvalue at \(H=1\) is 1398.95 on a 96-cell grid and 1425.57 on a 768-cell grid, approaching the Galerkin result 1429.19. This sensitivity at the poles matters for near-threshold timings. The model data and logs store the sampled times and all parameters needed to reproduce each comparison.

\clearpage
\section*{Supplementary Methods S2}\label{supplementary-methods-s2}

\subsection{Model parameters and numerical integration}\label{model-parameters-and-numerical-integration}

Distance is in\,\(\mu\mathrm{m}\) and time is in minutes. On a section of length 160 we initialize \(u=[1-\tanh((x-x_s)/2)]/2\) with \(x_s=18\) and \(b=i=m=0\). The no-seed control has \(u=0\). We smooth \(u\) with a Gaussian of standard deviation 0.85 using nearest-value extension. A causal recurrence with weight \(\exp(-\Delta x/L)\) computes the integral for piecewise constant input at cell edges. We average the two adjacent edge values at each center. The resting gap \(g_0=2\), fold depth parameter \(H_d=8\), reach \(L=3.3\) and offset \(\delta=0\) define the reference geometry.

One minute corresponds to \(\kappa=0.8\) model time units. The coefficients per model time are \(F=k=1\), \(k_m=1.5\), \(r=1.8\), with relaxation time \(\tau_i=0.6\) in model units. The surface diffusivity \(D=0.25\) and regularization coefficient \(E=1.25\) are in square micrometers per model time unit. The dimensionless parameters are \(a=1\), \(\gamma=0.9\), \(\zeta=3\) and \(\theta=0.055\). This conversion rescales all dynamics together. The two reference observables do not identify this parameter set uniquely.

We use a cell-centered grid with zero boundary flux, explicit Euler steps and a centered difference for the fold regularizer. For the scalar surface species we update \(Jw\) by reaction and opposing face fluxes on the current geometry, then divide by the updated area factor. In a section, the face coefficient is the reciprocal of the mean neighboring \(J\). On a sheet we average the diagonal metric density and the mixed flux at the face, limiting outgoing transport per face to one fifth of the donor's previous amount. On random nonuniform fields the summed internal fluxes cancel within \(10^{-10}\) for each species. The reference section uses \(\Delta x=0.5\) and \(\Delta t=0.01\).

\subsection{Estimation and sensitivity}\label{estimation-and-sensitivity}

Every 0.2 min we linearly interpolate the rightmost threshold crossing. We sample MyoII at distances \(d=0,0.25,\ldots,30\) ahead of that crossing. Over 13--26 min we average the registered profiles and subtract the mean at 30. We estimate positive amplitude and length by unweighted least squares in activity space against \(B\exp(-d/\lambda)\). For the independent activation contour we use the midpoint between the instantaneous MyoII maximum and its value at the anterior boundary. All velocities are ordinary least-squares slopes against time. A slope for a prescribed trajectory represents imposed motion. A weak residual at a stationary seed is excluded from biological comparisons of traveling waves.

For \((\Delta x,\Delta t)=(0.5,0.01),(0.25,0.005),(0.125,0.00125)\) the reference speeds were 2.202, 2.192 and 2.186\,\(\mu\mathrm{m}\)/min. Fitted lengths were 3.208, 3.206 and 3.206\,\(\mu\mathrm{m}\). Varying the front threshold from 0.05 to 0.20 gave lengths of 3.19--3.43\,\(\mu\mathrm{m}\) and speeds near 2.20\,\(\mu\mathrm{m}\)/min. The finer perturbation runs at \((0.25,0.005)\) gave speeds of 3.479 and 3.449\,\(\mu\mathrm{m}\)/min. To test the direction of change we varied one of \(L\) (2.8--3.8), \(\theta\) (0.0495--0.0605), \(\zeta\) (0--12), \(D\) (0--1) and \(\gamma\) (0--1.8) over five values per axis, counting the common reference once. This design tests local sensitivity along selected axes. The additional reach sweep uses a longer domain of 260\,\(\mu\mathrm{m}\) to avoid boundary interference.

\subsection{Leading-edge length}\label{leading-edge-length}

Write \(d=x-vt\) up to an additive constant. Suppose \(\delta=0\) and the smoothed fold decays faster than \(\exp(-d/L)\) ahead of the front. The convolution then gives \(C\simeq C_0\exp(-d/L)\) and the correction to the area factor is second order in the slope. The resting state has \(b_0=F/(F+2k)\), \(i_0=0\) and \(m_0=0.04b_0<\theta\) for the inputs considered. The linearized system is triangular in the sense that proximity drives both receptor and integrin activity at first order and both feed MyoII. For a scalar perturbation \(w\) with loss rate \(\alpha\) and forcing \(sC\),

\[
-vw'=\kappa(Dw''-\alpha w+sC),\qquad
w_p=\frac{sC_0\,e^{-d/L}}{\alpha+v/(\kappa L)-D/L^2}.
\]

This particular solution holds away from resonance. The positive inverse length of the decaying homogeneous mode is \((v/\kappa+\sqrt{(v/\kappa)^2+4D\alpha})/(2D)\) for \(D>0\). When this exceeds \(1/L\) at each step and the forcing coefficient is nonzero, the slow tail inherits \(L\). A log-linear fit over 5--15\,\(\mu\mathrm{m}\) gave 3.270, 3.277 and 3.279\,\(\mu\mathrm{m}\) for the reference, doubled input and reduced uptake, respectively. These tail estimates and the whole leading-profile fits use different windows and loss functions.

\subsection{A sheet embedded in three dimensions}\label{a-sheet-embedded-in-three-dimensions}

The sheet has width 32\,\(\mu\mathrm{m}\) and starts with \(x_s(y)=18+3\cos(2\pi y/32)\). On grids \((\Delta x,\Delta y,\Delta t)\) of \((0.5,1,0.02)\), \((0.5,0.5,0.01)\) and \((0.25,0.5,0.01)\) the speed of the mean of row-wise front positions was 2.153, 2.053 and 2.023\,\(\mu\mathrm{m}\)/min. The final ranges of row positions were 3.00, 5.51 and 5.83\,\(\mu\mathrm{m}\) from an initial range of about 6\,\(\mu\mathrm{m}\). The last check used a 120\,\(\mu\mathrm{m}\) long sheet and 1 min sampling. Propagation persisted across grids. The transverse deformation remains sensitive to resolution, so we draw no quantitative conclusion about its smoothing.

\begin{figure}[!htbp]
\centering
\includegraphics[width=0.98\linewidth,height=.60\textheight,keepaspectratio]{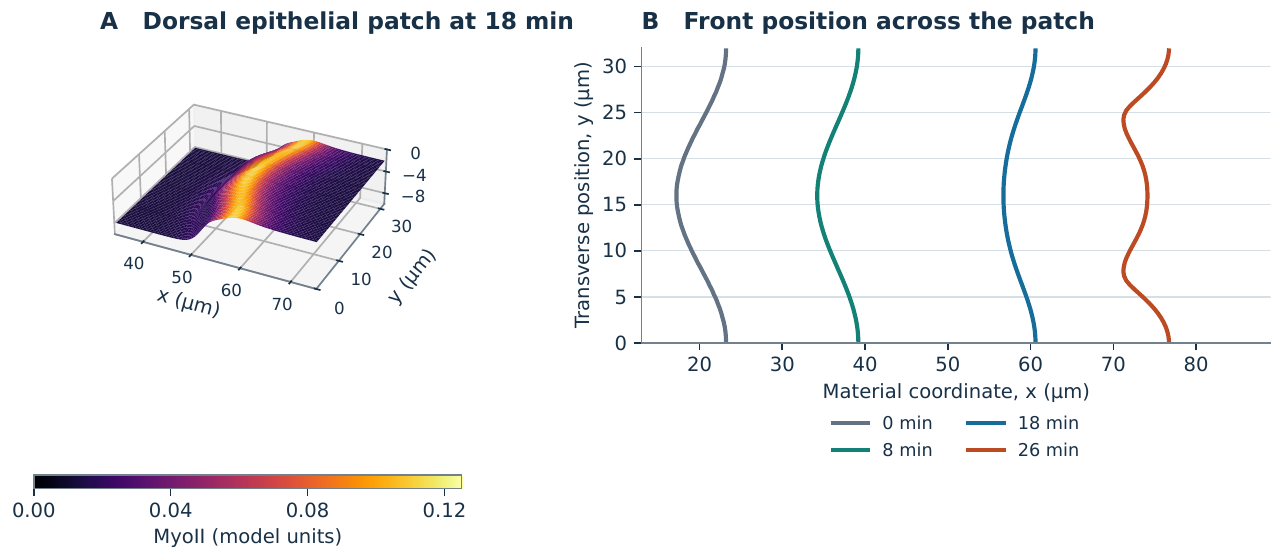}
\par\smallskip
\begin{minipage}{.98\linewidth}\small
\textbf{Figure S2. Propagation across a curved epithelial patch.} (A) Apical surface in the central region at 18 min on the second grid. Height is \(-h\) in\,\(\mu\mathrm{m}\). Color represents local MyoII. (B) Anterior front position in each transverse row at four times. The initial corrugation tests propagation away from a straight seed.
\end{minipage}
\end{figure}

\clearpage\section*{Supplementary Methods S3}\label{supplementary-methods-s3}

\subsection{Attachment kinetics and selection of model parameters}\label{attachment-kinetics-and-selection-of-model-parameters}

M4 uses \(K=400\), \(b_c=0.375\), \(\tau_p=1\) model time unit, \(R_d=100\), \(u_d=0.15\), \(\eta=40\) and \(\chi=0.10\). The large value of \(K\) acts on the product of integrin activity and excess receptor activity. These coefficients refer to scaled variables. The release transition was chosen to occur as local internalization develops. The attachment fraction is updated exactly over each time step with the rates frozen at the beginning of that step. With \(Q=Ki[b-b_c]_+\) and \(p_*=Q/(Q+R)\),

\[
p^{n+1}=p_*+(p^n-p_*)\exp[-\kappa(Q+R)\Delta t/\tau_p].
\]

This update preserves \(0\le p\le1\). The other variables use the current value of \(p\). The instantaneous limit instead sets \(p=p_*\) before computing all sources. The constant-release comparison sets \(R_d=0\) and retains basal release. For the drag-only, recruitment-only and M3 recovery runs we set \(\chi=0\), \(\eta=0\), or both to zero, respectively. The recruitment-only domain extends to 380\,\(\mu\mathrm{m}\) because of faster advance.

The choice of attachment law followed exploratory trials of local and spatially averaged resistance. We selected one illustrative set after inspecting the effects on speed, length and the separation of fold contours. To show how this selection influences the result, we report a grid of \(K\in\{200,400,600\}\), \(\eta\in\{20,40,80\}\) and \(\chi\in\{0.10,0.15,0.20\}\) with all other quantities fixed and \(\Delta t=0.02\) min. Each combination has its own reference and two perturbations. A combination meets the joint criterion if both perturbations increase the fitted length and decrease the speeds of both contours. The count is descriptive. It is sensitive to the grid and to small differences near equality.

In a separate local check at \(\Delta t=0.01\) min we varied each of the seven M4 parameters individually by 20\% in each direction, except for \(b_c\), which took values 0.35 and 0.40. Under doubled input, the resulting leading speeds spanned 1.58--1.99\,\(\mu\mathrm{m}\)/min and fitted lengths spanned 5.05--5.72\,\(\mu\mathrm{m}\). A dose sweep varied \(F\) from 1 to 2.2 in steps of 0.05 on a 200\,\(\mu\mathrm{m}\) domain. At \(F=1.10\) a lower \(b_c=0.35\) gave a leading speed of 1.54\,\(\mu\mathrm{m}\)/min compared with its own reference of 2.06 on the finer grid. Hence the small-input acceleration at the nominal threshold is conditional.

\subsection{Section and sheet verification}\label{section-and-sheet-verification}

For doubled input the three section grids of S2 gave speeds of 1.754, 1.756 and 1.758\,\(\mu\mathrm{m}\)/min and lengths of 5.397, 5.395 and 5.395\,\(\mu\mathrm{m}\). The longer runs on a 255\,\(\mu\mathrm{m}\) domain gave speeds of 1.760 and 1.765\,\(\mu\mathrm{m}\)/min over 30--55 min under doubled input and halved uptake, respectively. The maximum difference between leading and middle speeds in these two late runs was below 0.001\,\(\mu\mathrm{m}\)/min. Varying the registration contour from 0.05 to 0.20 changed the fitted length under doubled input from 4.81 to 5.76\,\(\mu\mathrm{m}\), so the closeness to a particular measured value depends on the registration convention.

The standard sheet uses \((\Delta x,\Delta y,\Delta t)=(0.5,0.5,0.01)\) and width 32\,\(\mu\mathrm{m}\). It starts from \(x_s(y)=18+A_s\cos(2\pi y/32)\) with \(A_s=0,1,3\) in\,\(\mu\mathrm{m}\). We sample each row every minute and fit the mean of row positions for each contour. The longitudinal check uses \((0.25,0.5,0.005)\) on a 120\,\(\mu\mathrm{m}\) domain. The transverse check uses \((0.5,0.25,0.005)\) on a 125\,\(\mu\mathrm{m}\) domain. Standard runs use a 160\,\(\mu\mathrm{m}\) domain. The sheet comparison uses contour positions directly and does not require a leading-profile fit.

\begin{figure}[!htbp]
\centering
\includegraphics[width=0.98\linewidth,height=.60\textheight,keepaspectratio]{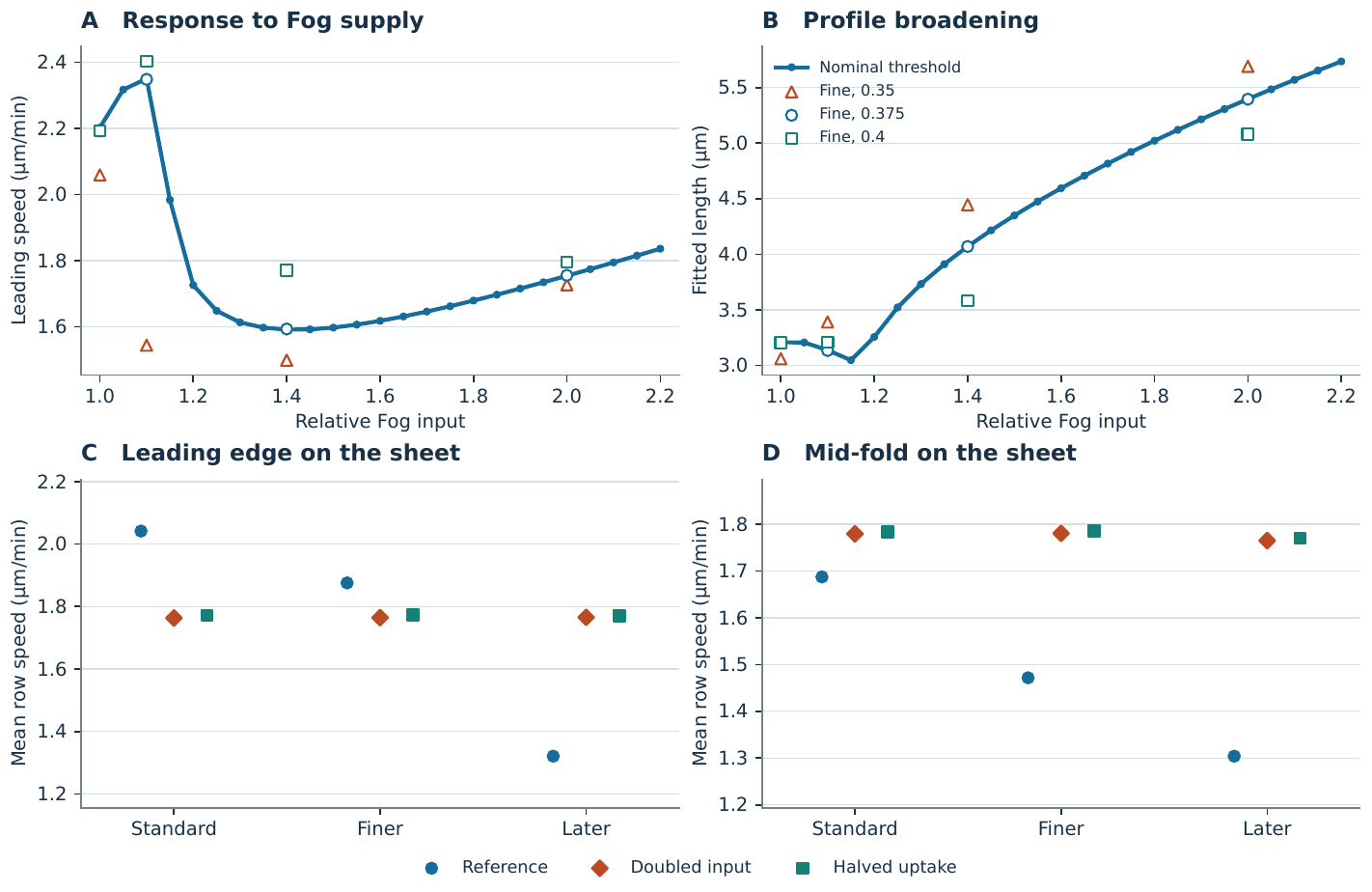}
\par\smallskip
\begin{minipage}{.98\linewidth}\small
\textbf{Figure S3. Threshold and contour sensitivity in M4.} (A,B) Relative Fog input, leading speed and MyoII decay length in sections. The line shows the nominal threshold. Open symbols give four inputs on the finer section grid at each of three thresholds. (C,D) The mean of row-wise front positions was evaluated on a sheet with \(A_s=3\,\mu\mathrm{m}\). Standard and finer longitudinal grids use 13--26 min. The later window uses 26--45 min on the standard grid.
\end{minipage}
\end{figure}

\end{document}